\pdfoutput=1
\documentclass[aps,prl,twocolumn,superscriptaddress,floatfix]{revtex4-2}

\usepackage{cmap}
\usepackage{lmodern}
\usepackage[dvipsnames,svgnames]{xcolor}
\usepackage{graphicx}
\usepackage{array}[=2016-10-06]
\usepackage{dcolumn}
\usepackage{bm}
\usepackage[T1]{fontenc}
\usepackage{amstext}
\usepackage{amsthm}
\usepackage{amsmath}
\usepackage{amsfonts}
\usepackage{amssymb}
\usepackage{float}
\usepackage{appendix}
\usepackage{multirow}
\usepackage{physics}

\usepackage[bookmarks,bookmarksnumbered]{hyperref}
\usepackage{bookmark}
\hypersetup{colorlinks,allcolors=black}

\usepackage{enumitem}
\usepackage{mathtools}
\usepackage{setspace}
\usepackage[singlelinecheck=off]{subcaption}
\usepackage{xspace}

\definecolor{bgcolor}{RGB}{214, 228, 211}
\theoremstyle{definition}

\def\BibTeX{{\rm B\kern-.05em{\sc i\kern-.025em b}\kern-.08em
    T\kern-.1667em\lower.7ex\hbox{E}\kern-.125emX}}

\newcommand{\rad}{\,\mathrm{rad}}

\newcommand{\fid}{\mathcal{F}}
\newcommand{\suscep}{\mathcal{S}}
\newcommand{\vecA}{\mathbf{A}}
\newcommand{\JF}[1]{J_{\fid}^{(#1)}}
\newcommand{\Usc}{U_{\text{sc}}}

\newcommand{\Uerr}{U_{\text{err}}}

\newcommand{\Hs}{H_{\text{s}}}
\newcommand{\Hc}{H_{\text{c}}}
\newcommand{\Hn}{H_{\text{n}}}

\newcommand{\Hnrot}{\tilde{H}_{\text{n}}}

\newcommand{\objgate}{G}

\newcommand{\Sn}[1]{\suscep^{(#1)}}
\newcommand{\Favg}{\fid_{\text{avg}}}
\newcommand{\Cvec}{\mathbf{C}}

\newcommand{\Nkone}{629}
\newcommand{\Nktwo}{2566}
\newcommand{\plateauOne}{4.7\%}
\newcommand{\plateauTwo}{10.5\%}
\newcommand{\plateauRef}{2.3\%}
\newcommand{\dTcrossOne}{2.4}
\newcommand{\dTcrossTwo}{4.4}
\newcommand{\dTcrossRef}{0.28}
\newcommand{\XYZN}{266}
\newcommand{\XYZplateau}{2.3\%}
\newcommand{\XYZplateauX}{2.7\%}
\newcommand{\XYZplateauY}{4.1\%}
\newcommand{\XYZplateauZ}{6.3\%}

\makeatletter
\providecommand{\xrautoref}[2]{%
  \@ifundefined{#1autorefname}{}{\csname #1autorefname\endcsname~}\ref{#2}}
\makeatother

\begin{document}
\title{Robustness Level Sets for Parametric Quantum Gate Synthesis}
\author{Huiqi Xue}
\affiliation{International Quantum Academy, Shenzhen 518048, China}
\author{Xiu-Hao Deng}
\email{dengxiuhao@iqasz.cn}
\affiliation{International Quantum Academy, Shenzhen 518048, China}
\affiliation{Shenzhen Branch, Hefei National Laboratory, Shenzhen, 518048, China.}

\begin{abstract}
A robust pulse is traditionally obtained by optimizing the fidelity of one target gate at a time, each gate on its own landscape. The pulses of a gate family are then unrelated to one another, and the continuity between neighbouring gates is under-exploited. To capture this intrinsic continuity, we propose the target-independent quantum control robustness landscape (QCRL), which is defined from the lowest-order terms of the Magnus expansion of the error propagator in the toggling frame. Robust controls of every parametric gate lie on the same level set of this landscape, which is locally a smooth submanifold of dimension $p-r$ for $p$ control parameters and $r$ independent constraints. Traversing the level set produces the family, which is the essence of the proposed algorithm, robustness-invariant pulse variation (RIPV). It is a predictor--corrector continuation that varies one optimized seed pulse along the submanifold while holding the $r$ constraints, the dimensionless components of these lowest-order Magnus terms, at zero to within $10^{-10}$. For $R_x(\theta)$ under quasistatic detuning noise, a single sweep along the level set spans the full family at first order and at first-plus-second order in the noise strength. Every pulse keeps an average gate fidelity above $0.999$, computed by exact propagation, up to detunings of $4.7\%$ and $10.5\%$ of the peak control amplitude. The same construction yields a dual-control family robust to three-axis noise. By shifting from optimizing target-dependent fidelity to maintaining target-independent robustness, we unify the synthesis of robust gate families into a single geometric traversal.
\end{abstract}

\maketitle

\paragraph{Introduction.-} Under environmental noise~\cite{koch2022quantum,cheng2023noisy,campbellRoadsFaulttolerantUniversal2017,souza2011robust,genov2014correction,zhang2023geometric,khodjasteh2009dynamically}, a vector of control parameters $\vecA$ is traditionally optimized~\cite{caneva2011choppedCRAB,goerz2019krotov,khaneja2005optimalGrape} for a target-dependent objective such as gate fidelity, and this objective defines a quantum control landscape (QCL)~\cite{rabitzQuantumOptimallyControlled2004,chakrabarti2007quantum,hoLandscapeUnitaryTransformations2009,brifControlQuantumPhenomena2010,dominyExploringFamiliesQuantum2008,chen2015near}. Each target gate $\objgate$ has its own fidelity function $\JF{\objgate}(\vecA)$, so changing the target changes the landscape. The noise model, however, does not change with the target, and neither does the robustness of a pulse against it.

This target dependence shapes how control spaces are understood~\cite{ge2022optimization,birteaConstraintOptimizationSU2022,defouquieresCloserLookQuantum2013,pechen2008control,russellControlLandscapesAre2017,pechenAreThereTraps2011,polack2009uncontrollable,wuSingularitiesQuantumControl2012}. Sweeping a continuous parameter, such as the angle $\theta$ of $R_x(\theta)$ in variational algorithms~\cite{Cerezo2021}, gives each value of $\theta$ its own landscape $\JF{\objgate(\theta)}(\vecA)$. Since the fidelity is continuous in $\theta$, this family of landscapes deforms continuously with the gate, and in principle the optima of neighbouring gates are neighbours in control space. The deformation is not a translation, however. As $\theta$ changes, the highly non-linear landscape also twists, so the optimum of one gate does not simply carry over to the next. Following the optimum from gate to gate is neither mathematically straightforward nor numerically simple. There is also no simple measure of the distance between neighbouring optima, so one cannot tell whether they can be interpolated. In common practice each gate is therefore optimized independently, which does not exploit the similarity of neighbouring landscapes~\cite{luchi2023control} (Sec.~\ref{sec:S-qcl}).

Previous efforts learn the control map by neural-network meta-optimization~\cite{preti2022continuous,sauvage2022optimal}, coordinate many per-target optimizations~\cite{chadwick2023efficient,de2024pulse}, or calibrate on hardware~\cite{demoContinuousTwoQubitGates,chen2025efficient}. All of them optimize the fidelity of each sampled gate separately and then assemble the family from these samples. Robust per-target optimization~\cite{dong2023learning,cao2024robust,kosut2022robust} and fidelity level sets~\cite{chen2015near} likewise start from the fidelity of a single target gate. Level-set traversal itself is well established, for example in D-MORPH~\cite{rothmanExploringLevelSets2006,dominyExploringFamiliesQuantum2008} and in predictor--corrector continuation~\cite{allgower_georg_2003,dickson2006condition}, but what these methods preserve is a property of one target. We instead preserve a target-independent \emph{robustness}.

\begin{figure*}[htb]
  \centering
  \IfFileExists{Fig1.pdf}{\includegraphics[width=\textwidth]{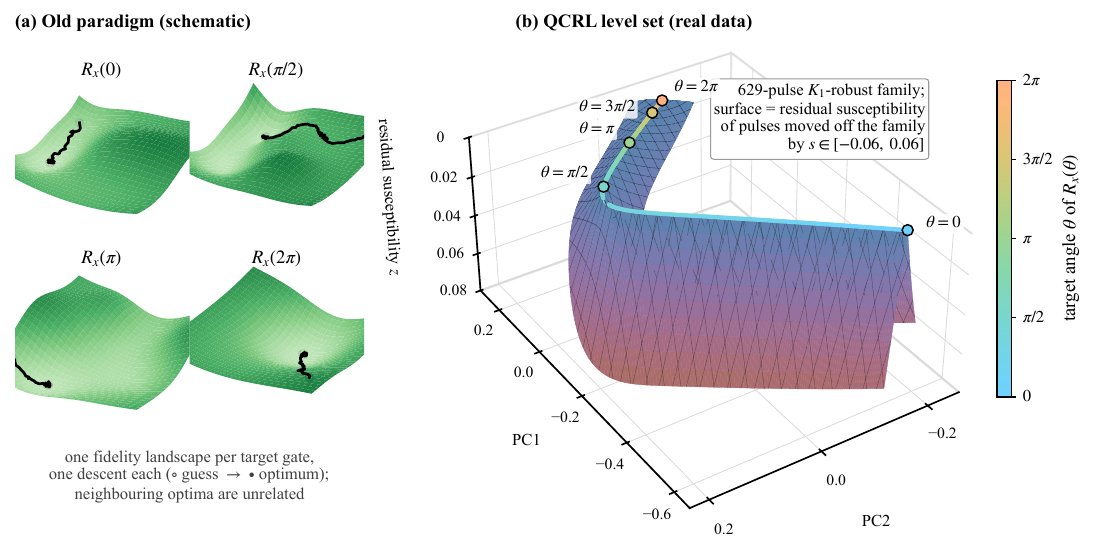}}{\fbox{\parbox{\textwidth}{\centering\vspace{3em}missing Fig1.pdf\vspace{3em}}}}%
  \begin{subfigure}{0pt}\phantomcaption\label{fig:old_paradigm}\end{subfigure}%
  \begin{subfigure}{0pt}\phantomcaption\label{fig:new_paradigm}\end{subfigure}%
  \caption{QCL versus QCRL for \(R_x(\theta)\). (a) QCL paradigm: each \(\theta\) has its own landscape and its own optimization. (b) QCRL paradigm: the robust controls of all \(R_x(\theta)\) lie on one level set. The vertical axis, pointing down, is the residual susceptibility \(z=\lVert(m_{1,y},m_{1,z})\rVert\), the dimensionless first-order sensitivity of the gate to the detuning; the smaller it is, the more robust the pulse. It vanishes on the level set, and the computed \Nkone{}-pulse first-order family (colour: \(\theta\)) runs there. The surface shows how \(z\) grows for pulses moved off the family. The control space has seven dimensions, so we project it by principal component analysis onto the two leading principal components of the family, PC1 and PC2, its two directions of largest spread (Sec.~\ref{sec:S-pca}).}
  \label{fig:old_new_paradigm}
\end{figure*}

A pulse needs robustness in the first place because the parameters of a real device drift and never match the theoretical or numerical model exactly. If the pulse tolerates at least the most common noise, it still gives a good fidelity when the device departs slightly from the ideal model. In the usual practice, the fidelity is optimized first and the robustness afterwards, or the two are optimized together as a joint objective. Either way the fidelity is part of the objective, and the optimization is therefore tied to one gate. Here we keep the robustness invariant and leave the fidelity out of the problem altogether. We quantify robustness as the noise susceptibility of the whole controlled trajectory under a fixed noise model, given by the lowest-order terms of the Magnus expansion of the error propagator. This quantity does not depend on the target gate, so it defines one landscape for all gates of a family, which we call the quantum control robustness landscape (QCRL). The robust pulses of every gate lie on one level set of the QCRL (Fig.~\ref{fig:old_new_paradigm}), and we move along a path in this level set. This path sweeps the gate parameter $\theta$, and the noiseless gate of every pulse on it is the parameterized gate $\objgate(\theta)$ itself, so each gate is reached when the sweep passes it and its fidelity needs no separate treatment. This continuation constitutes a core part of the proposed algorithm, called robustness-invariant pulse variation (RIPV). Each step moves tangentially to this level set in the direction in which $\theta$ changes fastest and then returns to it at the requested value of $\theta$. In this way RIPV continues one robust seed pulse into the whole family. Nothing needs to be optimized after the seed.

\paragraph{The Robustness Level Sets.-}We consider a quantum system with total Hamiltonian $H(t) = \Hs + \Hc(\vecA,t) + \Hn$, where $\Hs$ is the static system Hamiltonian (zero in all examples below), $\Hc(\vecA,t)$ the coherent control parameterized by $p$ real parameters $\vecA\in\mathbb{R}^p$, and $\Hn$ the noise. Let $\Usc(t)$ be the noiseless propagator generated by $\Hs+\Hc$. Time arguments are omitted where no confusion arises. Gate closeness is measured by the average gate fidelity
\begin{equation}
  \Favg(U,\objgate)=\frac{\Tr(MM^\dagger)+|\Tr M|^2}{d(d+1)},\qquad M=U\objgate^\dagger,
  \label{eq:fidelity}
\end{equation}
for a $d$-dimensional Hilbert space~\cite{pedersen2007fidelity,nielsen2002simple}, and we report the infidelity $1-\Favg$ (Supplementary Materials, Sec.~\ref{sec:S-qcl}). We work in the toggling frame of the control Hamiltonian, i.e., the interaction picture with respect to $\Usc(t)$. In this frame the noise acts through the error propagator over the gate time $T$, $\Uerr(T) = \mathcal{T} \exp[-i \int_0^T \Hnrot(t) dt]$, with $\Hnrot(t) = \Usc^\dagger(t) \Hn \Usc(t)$. This frame follows the noiseless controlled evolution, so the error propagator contains only the effect of the noise.

Rather than integrating the fidelity over the noise distribution (Sec.~\ref{sec:S-robustness}), we exploit the fact that the dominant noise is often quasistatic, that is, constant during the gate but varying from shot to shot. We write $\Hn=\delta\,h_{\mathrm n}$, with a fixed operator $h_{\mathrm n}$ and a quasistatic noise strength $\delta$ that is small compared to the control. The error propagator $\Uerr(T)$ is then given by the Magnus expansion~\cite{magnus1954exponential,blanes2009magnus}
\begin{equation}
    \Uerr(T) = \exp\left[-i \delta M_1(T) - \frac{1}{2}\delta^2 M_2(T) + \mathcal{O}(\delta^3)\right],
    \label{eq:magnus}
\end{equation}
with $M_1=\int_0^T\tilde h_{\mathrm n}(t)\,dt$ and $M_2=\int_0^T dt\,[\tilde h_{\mathrm n}(t),\int_0^t\tilde h_{\mathrm n}(t')dt']$, where $\tilde h_{\mathrm n}(t)=\Hnrot(t)/\delta$. We call $M_n$ the $n$-th order \emph{susceptibility}, since it determines how susceptible the error is to the perturbation at order $\delta^n$. For display we use the dimensionless scalar
\begin{equation}
\Sn{n}(\vecA) = \frac{\lVert M_n(T) \rVert_\text{F}}{T^n} ,
\label{eq:suscep}
\end{equation}
with $\lVert \cdot \rVert_\text{F}$ the Frobenius norm. Over the control parameters, these norms of the lowest-order Magnus terms form the QCRL. The susceptibilities are linked to the infidelity only conditionally. Once $\Sn{1},\dots,\Sn{n-1}$ are suppressed and the global-phase components are removed, the leading contribution of $\delta^n M_n$ to $1-\Favg$ is proportional to $(\delta T)^{2n}[\Sn{n}]^2$; this is why $\Sn{n}$ is defined with the Frobenius norm. We use the susceptibilities as a proxy and verify every pulse against the exact infidelity. Here and below, exact propagation means propagating the full Hamiltonian $H(t)$ numerically at a fixed $\delta$, without the Magnus expansion, and exact quantities are computed this way (Sec.~\ref{sec:S-pulse}).

RIPV constrains not the scalar norm but the vector of independent components. We write $\log\Uerr=-i[\delta K_1+\delta^2K_2+\mathcal O(\delta^3)]$ with Hermitian $K_n$, where $K_1=M_1$ and $K_2=-\tfrac{i}{2}M_2$ (conventions in Sec.~\ref{sec:S-robustness}). Removing the trace part of each $K_n$ and expanding the traceless remainder $\bar K_n$ in an orthonormal basis $B_a$ of traceless Hermitian operators gives the components $m_{n,a}=\Tr(B_a\bar K_n)/T^n$. Robustness to a given order means that all components up to that order vanish. The components that the given control and noise can produce form the constraint vector $\Cvec(\vecA)$, and $\Cvec=0$ is a set of $r$ equations on the $p$ control parameters, one per component. Where the Jacobian $J_{\Cvec}=\partial\Cvec/\partial\vecA$ has constant rank $r$, the implicit function theorem makes the level set $\Cvec=0$ locally a smooth submanifold of dimension $p-r$. It does not imply that this level set stays connected across the whole family, which we therefore test numerically. This level set does not depend on the choice of norm, since $\Sn{n}=0$ if and only if $m_{n,a}=0$ for all $a$, and the Frobenius and operator norms differ only away from it. The norm $\lVert\Cvec\rVert$, which we call the residual, measures how far a pulse is from the level set, and every family reported below is held at $\lVert\Cvec\rVert\le10^{-10}$ at every pulse.

\begin{figure*}[thbp]
  \centering
  \IfFileExists{Fig2.pdf}{\includegraphics[width=\textwidth]{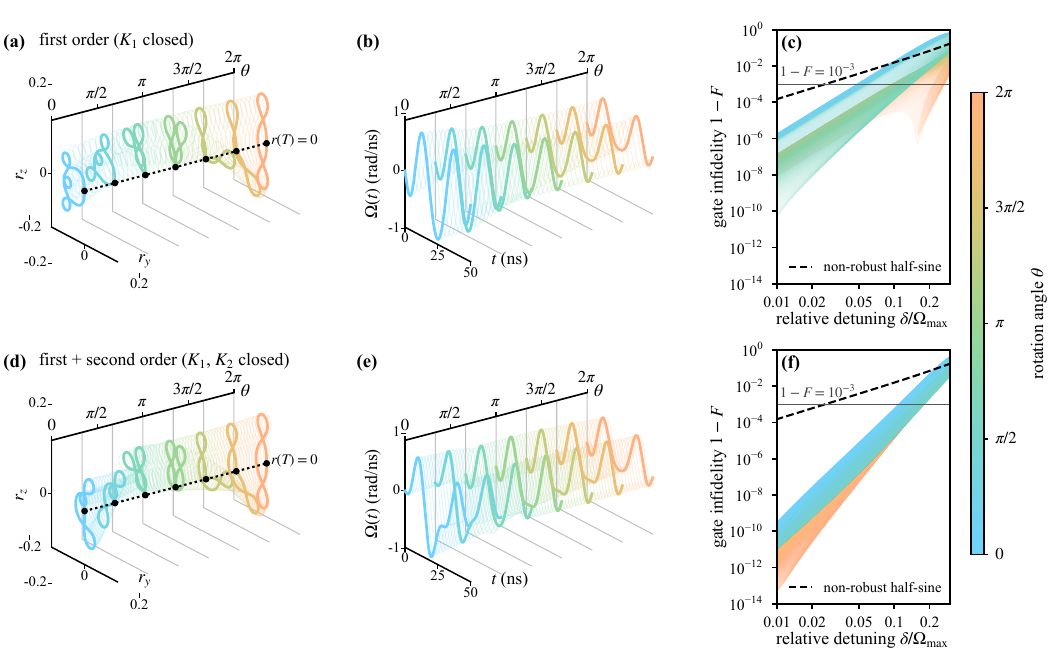}}{\fbox{\parbox{\textwidth}{\centering\vspace{3em}missing Fig2.pdf\vspace{3em}}}}%
  \begin{subfigure}{0pt}\phantomcaption\label{fig:rob1_qeed}\end{subfigure}%
  \begin{subfigure}{0pt}\phantomcaption\label{fig:rob1_pulses}\end{subfigure}%
  \begin{subfigure}{0pt}\phantomcaption\label{fig:rob1_noiseFid}\end{subfigure}%
  \begin{subfigure}{0pt}\phantomcaption\label{fig:rob2_qeed}\end{subfigure}%
  \begin{subfigure}{0pt}\phantomcaption\label{fig:rob2_pulses}\end{subfigure}%
  \begin{subfigure}{0pt}\phantomcaption\label{fig:rob2_noiseFid}\end{subfigure}%
  \caption{Robust \(R_x(\theta)\) families from one seed, \(\theta\in[0,2\pi]\) (colour; seven pulses highlighted). Top row: first-order family (K1-Y, K1-Z locked; \Nkone{} pulses). Bottom row: first- plus second-order family (K2-X also locked; \Nktwo{} pulses). (a),(d) Error curves \(\mathbf r(t)=\tfrac{1}{2T}\int_0^t(\sin\vartheta(t'),\cos\vartheta(t'))\,dt'\), the dimensionless \((y,z)\) components of \(M_1(t)\); here \(\vartheta(t)=\int_0^t\Omega(s)\,ds\) is the rotation angle generated by the pulse up to time \(t\), without noise, which reaches the target angle \(\theta\) at \(t=T\). Dots mark \(\mathbf r(T)=0\), the first-order closure; zero enclosed area \(\Leftrightarrow\) second-order robust. (b),(e) Pulses \(\Omega(t)\). (c),(f) Exact \(1-\Favg\) versus \(\delta/\Omega_{\max}\) for every pulse of the family (\(\Omega_{\max}\): peak control amplitude); dashed: the non-robust half-sine \(\Omega_{\max}\sin(\pi t/T)\) of area \(2\pi\); thin line: \(10^{-3}\). (Secs.~\ref{sec:S-r1}--\ref{sec:S-r2}).}
  \label{fig:rob1_and_rob2}
\end{figure*}

\begin{figure*}[thbp]
  \centering
  \IfFileExists{Fig3.pdf}{\includegraphics[width=\textwidth]{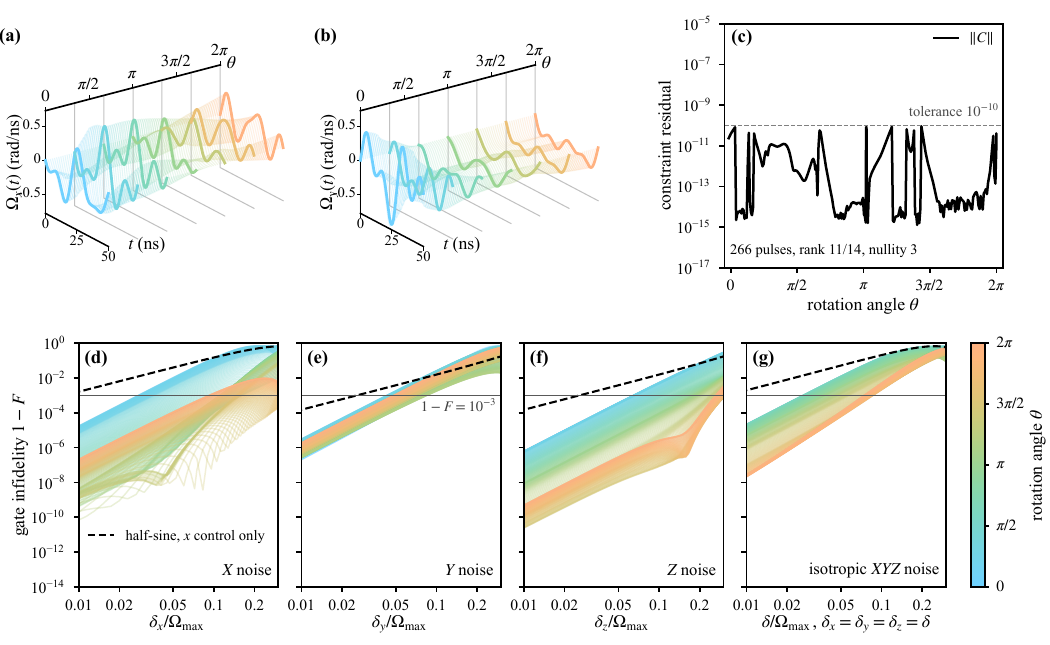}}{\fbox{\parbox{\textwidth}{\centering\vspace{3em}missing Fig3.pdf\vspace{3em}}}}%
  \begin{subfigure}{0pt}\phantomcaption\label{fig:3noise_pulses}\end{subfigure}%
  \begin{subfigure}{0pt}\phantomcaption\label{fig:3noise_XYZnoiseFid}\end{subfigure}%
  \begin{subfigure}{0pt}\phantomcaption\label{fig:3noise_S1_xyz}\end{subfigure}%
  \begin{subfigure}{0pt}\phantomcaption\label{fig:3noise_theta_yz}\end{subfigure}%
  \begin{subfigure}{0pt}\phantomcaption\label{fig:3noise_y}\end{subfigure}%
  \begin{subfigure}{0pt}\phantomcaption\label{fig:3noise_z}\end{subfigure}%
  \begin{subfigure}{0pt}\phantomcaption\label{fig:3noise_iso}\end{subfigure}%
  \caption{Robust \(R_x(\theta)\) against simultaneous quasistatic \(\sigma_x,\sigma_y,\sigma_z\) noise with two controls \(\Hc = \tfrac{1}{2}(\Omega_x\sigma_x + \Omega_y\sigma_y)\) (\XYZN{} pulses, one seed; colour encodes \(\theta\)). (a),(b) \(\Omega_x(t)\), \(\Omega_y(t)\), with seven pulses at \(\theta=0,\pi/3,\dots,2\pi\) highlighted. (c) Residual \(\lVert\Cvec\rVert\) along the sweep (dashed: tolerance \(10^{-10}\)); the Jacobian has rank 11 of 14 throughout. (d--g) Exact \(1-\Favg\) versus the relative noise strength \(\delta_k/\Omega_{\max}\) for \(\sigma_x\), \(\sigma_y\), \(\sigma_z\) and isotropic noise (\(\delta_x=\delta_y=\delta_z\); \(\Omega_{\max}\): peak of \(|\boldsymbol\Omega|\)); thin line: \(10^{-3}\); dashed: the non-robust half-sine (\(x\) control only) under the same noise. Details in Sec.~\ref{sec:S-xyz}.}
  \label{fig:robust-xyz-noise}
\end{figure*}

\paragraph{Robustness-Invariant Pulse Variation.-}RIPV is not an optimizer. It varies the solution, sweeping $\theta$ while keeping $\vecA$ on the level set $\Cvec=0$. So keeping the constraints is our purpose here, and they are no longer obstacles. Every intermediate pulse is part of the result. The angle $\theta$ that RIPV sweeps is read from the noiseless unitary generated by the control, which we parameterize locally as $U(\vecA) = \exp[-i(\theta(\vecA)\sigma_\text{ideal}/2 + \sum_j \phi_j \sigma_j/2)]$, where $\theta$ is the rotation angle about the desired generator $\sigma_\text{ideal}$ ($\sigma_x$ for $R_x$) and the $\phi_j$ are spurious rotations about the remaining generators $\sigma_j$ (the Pauli matrices for a qubit). The constraint vector therefore holds two kinds of conditions: robustness conditions, $m_{n,a}=0$, and gate conditions, $\phi_j=0$ for every unwanted rotation the control can produce, so that every pulse realizes the intended rotation. The gate conditions are added to the robustness components above, and $r$ counts both. Geometrically, one step moves along the $(p-r)$-dimensional level set $\mathcal Z=\{\Cvec=0\}$ from the slice $\mathcal Z_\theta$ of one angle to the neighbouring slice $\mathcal Z_{\theta+\Delta\theta}$, one angle step $\Delta\theta$ away. Each step consists of a predictor followed by a corrector. The predictor moves the pulse along the tangent plane of the level set $\mathcal Z$ toward the next angle. Because the level set $\mathcal Z$ is curved, this straight step leaves it slightly, and the corrector pulls the pulse back onto it.
\begin{itemize}
\item \emph{Predictor:} the pulse is moved to
\begin{equation}
  \vecA_{\rm p}=\vecA+\Delta\theta\,v,
  \label{eq:predstep}
\end{equation}
so $v$ is the velocity $d\vecA/d\theta$ along the family. The step $\Delta\theta\,v$ should keep $\Cvec=0$ to first order, $J_{\Cvec}v=0$, and change the angle by exactly the requested $\Delta\theta$. To first order it changes the angle by $\Delta\theta\,\nabla\theta^{\mathsf T}v$, where $\nabla\theta=\partial\theta/\partial\vecA$ is the gradient of the gate angle, so the realized change equals the requested one when $\nabla\theta^{\mathsf T}v=1$. The first condition confines $v$ to the tangent plane of the level set $\mathcal Z$, spanned by the null basis $N$ of $J_{\Cvec}$ from a singular value decomposition. In this plane we take the direction in which $\theta$ grows fastest, the gradient of $\theta$ restricted to the level set, and scale it to meet the second condition,
\begin{equation}
  v=\frac{NN^{\mathsf T}\nabla\theta}{\lVert N^{\mathsf T}\nabla\theta\rVert^2}.
  \label{eq:predictor}
\end{equation}
The family is the integral curve of this gradient flow on the level set $\mathcal Z$, and the sweep converges to it at first order in the step (Sec.~\ref{sec:S-branch-continuity}).
\item \emph{Corrector:} the predicted point $\vecA_{\rm p}$ misses the level set $\mathcal Z$ by $O(\Delta\theta^2)$, and the corrector brings it back with Newton's method. Starting from $\vecA_{\rm p}$, it updates the pulse repeatedly,
\begin{equation}
  \vecA\leftarrow\vecA+\Delta\vecA,
  \label{eq:corrstep}
\end{equation}
until it is back on the level set at the requested angle $\theta_{\rm req}=\theta_k+\Delta\theta$, where $\theta_k$ is the angle of the last accepted pulse. Each update $\Delta\vecA$ should bring the constraints to zero, $\Cvec(\vecA+\Delta\vecA)=0$, and the angle to its target, $\theta(\vecA+\Delta\vecA)=\theta_{\rm req}$. To first order in $\Delta\vecA$ these $r+1$ conditions are linear equations, and we take the smallest $\Delta\vecA$ that solves them,
\begin{equation}
  \begin{bmatrix} J_{\Cvec} \\ \nabla\theta^{\mathsf T} \end{bmatrix}\Delta\vecA
  = \begin{bmatrix} -\Cvec(\vecA) \\ \theta_{\rm req}-\theta(\vecA) \end{bmatrix}.
  \label{eq:corrector}
\end{equation}
The last row locks the angle at its target. The iterations bring the point to $\lVert\Cvec\rVert\le10^{-10}$ \emph{and} to the requested angle, that is, to the slice $\mathcal Z_{\theta_{\rm req}}$. The sweep is therefore monotone in $\theta$ by construction. Without the last row, the corrector would return the point to the level set but not necessarily at the requested angle (Sec.~\ref{sec:S-algorithm}).
\end{itemize}
The seed can come from any robust optimization, for example of a joint fidelity and robustness objective (Sec.~\ref{sec:S-algorithm}), and the family then costs one RIPV step per pulse. Between samples, cubic Hermite interpolation with the recorded tangents gives $\vecA(\theta)$ (Sec.~\ref{sec:S-branch-continuity}).

\paragraph{Single-Qubit Control.-}We now leave the general setting and first apply RIPV to a single qubit: the $R_x(\theta)$ family under quasistatic detuning noise, $\Hn = \delta\sigma_z/2$, with the control $\Hc=\Omega(t)\sigma_x/2$. In a single shot, this detuning is a fixed, coherent phase error. Because the detuning $\delta$, a shift of the qubit frequency, varies randomly from shot to shot, averaging over many shots turns it into inhomogeneous dephasing of the qubit. For a qubit the basis is $B_a=\sigma_a/\sqrt{2}$. The control only rotates the noise operator about $x$, so $\Hnrot(t)$ stays in the $y$--$z$ plane and $K_1$ has only $y$ and $z$ components, while $K_2$, built from commutators of two such operators, points only along $x$. The active constraint vector is therefore
\begin{equation}
  \Cvec(\vecA)=(m_{1,y},\,m_{1,z},\,m_{2,x}),
  \label{eq:Cvec}
\end{equation}
with components named K1-Y, K1-Z and K2-X. First-order robustness is $m_{1,y}=m_{1,z}=0$ ($r=2$), and first- plus second-order robustness is $\Cvec=0$ ($r=3$). With a single control axis $\phi_j\equiv0$, and $\theta(\vecA)=\int_0^T\Omega(t)\,dt$ is simply the pulse area, not reduced modulo $2\pi$. Hence $U(\vecA)=R_x[\theta(\vecA)]$ up to global phase.

The seed is the second-order robust $R_x(2\pi)$ pulse of Ref.~\cite{haiUniversalRobustQuantum2023}, written as a sine-windowed Fourier series with $p=7$ coefficients and gate time $T=50$~ns and corrected once onto $\Cvec=0$, with no amplitude bound imposed (Sec.~\ref{sec:S-pulse}). Its angle need not be exactly $2\pi$, because RIPV locks every later pulse to its requested angle. From this seed, RIPV sweeps $\theta$ over $2\pi$ while locking K1-Y and K1-Z (Fig.~\ref{fig:rob1_and_rob2}a--c). The sweep is monotone in $\theta$ and accepts \Nkone{} pulses, each with Jacobian rank $2$ and residual $\le10^{-10}$, so one sweep reaches every gate. This family is the one drawn in Fig.~\ref{fig:old_new_paradigm}b. The gates $\theta=0$ and $2\pi$ are reached by different pulses, because the family is parameterized by the pulse area, which is not reduced modulo $2\pi$.

The noise cancellation is visualized by quantum error evolution diagrams~\cite{hai2025geometric,zengGeneralSolutionInhomogeneous2018,barnesDynamicallyCorrectedGates2022,dong2021doubly}, which plot the components of $M_1(t)$ orthogonal to the control. A curve that returns to the origin means first-order robustness, and a closed curve of zero signed area means second-order robustness. Under exact propagation, all \Nkone{} pulses keep $1-\Favg<10^{-3}$ up to $|\delta|/\Omega_{\max}=\plateauOne$, where $\Omega_{\max}$ is the peak control amplitude (Fig.~\ref{fig:rob1_and_rob2}c, Table~\ref{tab:S-checkpoints}). A non-robust half-sine pulse of the same length, $\Omega(t)=\Omega_{\max}\sin(\pi t/T)$ with area $2\pi$, keeps it only up to \plateauRef. By $|\delta|/\Omega_{\max}\approx0.1$, however, the family's $\delta^{4}$ error has caught up with the half-sine's $\delta^{2}$, which motivates the second order.

Adding K2-X enforces second-order robustness. The closed, zero-area error curve must then self-intersect, which produces the multi-lobed curves in Fig.~\ref{fig:rob1_and_rob2}d (Sec.~\ref{sec:S-geometry}). The second-order sweep (\Nktwo{} pulses, rank $3$) keeps every pulse at $1-\Favg<10^{-3}$ up to $|\delta|/\Omega_{\max}=\plateauTwo$ (Fig.~\ref{fig:rob1_and_rob2}f; Sec.~\ref{sec:S-r2}).

\paragraph{Multi-Axis Noise.-}We extend the framework to simultaneous quasistatic perturbations along all three axes, $\Hn = \tfrac12(\delta_x\sigma_x + \delta_y\sigma_y + \delta_z\sigma_z)$ (Fig.~\ref{fig:robust-xyz-noise}). This requires two orthogonal controls $\Omega_x(t)$ and $\Omega_y(t)$, so $p=2\times7$. The constraint vector collects the nine first-order Pauli components $m^{(k)}_{1,a}$ of the three noise channels $k$ together with the spurious rotations $\phi_y$ and $\phi_z$, which gives $r=11$ independent constraints on $p=14$ parameters. The first-order term is linear in the three noise strengths, so a pulse that cancels each channel separately is first-order robust to any combination of them. In particular, if $\delta_x$, $\delta_y$ and $\delta_z$ vary independently from shot to shot with equal variance, the shot average acts at leading order as depolarizing noise, and the same pulses are robust to it. Sweeping from $\theta\approx\pi$ in both directions gives \XYZN{} pulses over $2\pi$. The sweep is monotone in each direction, with residual $\le10^{-10}$. Over the whole family, the worst pulse keeps $1-\Favg<10^{-3}$ up to a relative noise strength $\delta_k/\Omega_{\max}=$ \XYZplateauX{} ($\sigma_x$), \XYZplateauY{} ($\sigma_y$) and \XYZplateauZ{} ($\sigma_z$) for each channel alone. With all three at once (isotropic, $\delta_x=\delta_y=\delta_z$) it keeps this up to \XYZplateau{}, as the linearity predicts. The weakest pulses sit at small $\theta\lesssim\pi/4$ (Fig.~\ref{fig:robust-xyz-noise}; Sec.~\ref{sec:S-xyz}).

\begin{figure}[!b]
  \centering
  \IfFileExists{Fig4.pdf}{\includegraphics[width=\linewidth]{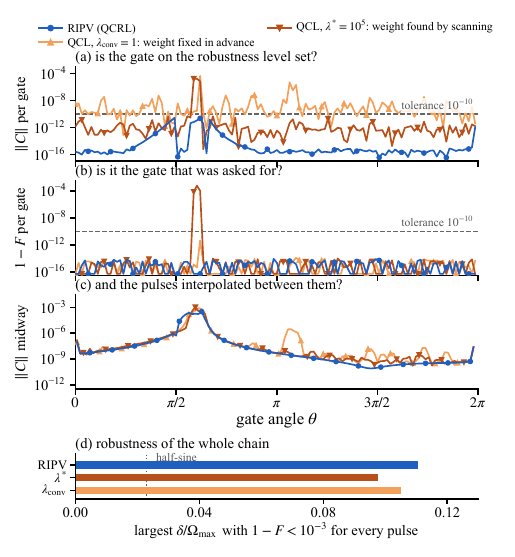}}{\fbox{\parbox{0.95\linewidth}{\centering\vspace{3.3in}missing Fig4.pdf\vspace{0.1in}}}}%
   \caption{A family of robust gates $0.05\,\rad$ apart, placed in two ways: by RIPV, and by per-gate fidelity optimization penalized by the robustness residual at two weights. $\lambda_{\rm conv}=1$ is fixed in advance, while $\lambda^{*}=10^{5}$ is the best of fifteen scanned weights (Sec.~\ref{sec:S-tradeoff}). (a) Residual $\lVert\Cvec\rVert$ per gate: the weight fixed in advance leaves 96 of 126 gates off the set, the scanned weight 3. (b) Infidelity against the requested gate: the weight fixed in advance is accurate, the scanned one is not (worst $6\times10^{-4}$). (c) Residual of the cubic-Hermite interpolant midway between consecutive samples, the same interpolation for all three. (d) Largest $\delta/\Omega_{\max}$ up to which every pulse of the family keeps the infidelity below $10^{-3}$.}
  \label{fig:sota}
\end{figure}

\paragraph{Discussion and outlook.-}The implicit function theorem guarantees only that the level set is \emph{locally} a submanifold of dimension $p-r$, but a single monotone sweep along it spans the whole $R_x(\theta)$ family at both orders.

\emph{One family versus isolated points.} Conventionally, the fidelity of each gate, possibly with a robustness penalty added, is optimized on that gate's own landscape. Here, instead, the robustness level is fixed as an equality constraint, and RIPV continues one solution along its level set. What the level set adds is not that each gate is robust but that the gates form \emph{one} family, a curve in the level set $\mathcal Z$: the integral curve of the gradient flow of $\theta$ (Sec.~\ref{sec:S-branch-continuity}). Three properties follow. (i) Consecutive samples interpolate on the level set. (ii) The sampled family converges with the step to one curve, which no algorithm knob selects. (iii) Hence robustness holds along the whole family, not only at the samples.

A robustness penalty, by contrast, needs a weight $\lambda$, and no rule fixes it [Fig.~\ref{fig:sota}, Sec.~\ref{sec:S-tradeoff}]. At the value one would fix in advance, $\lambda=1$, the gates are accurate, but only 30 of the 126 samples reach the level set. At the value found by scanning, $\lambda^{*}=10^{5}$, 123 samples reach it, but the worst gate has drifted from the requested one by $6\times10^{-4}$ in infidelity. No weight in the scanned range gives both. Moreover, $\lambda^{*}$ is the best of fifteen weights, each requiring a full 126-gate sweep, and the weights were ranked after the fact by the level-set criterion itself. What Fig.~\ref{fig:sota} shows at $\lambda^{*}$ is therefore an upper bound on the per-gate route, not what fixing a weight in advance delivers. RIPV needs no weight: all 126 samples lie at $\lVert\Cvec\rVert\le3\times10^{-11}$ at their requested angles, because the residual and the angle are both equations that the corrector solves.

Nor is RIPV a warm-started per-gate optimization. Without the predictor, RIPV simply warm-starts the corrector from the previous pulse, and it reproduces the same curve at about one more corrector iteration per step. That warm start stays on one target-independent landscape and returns to the level set at every step, whereas the per-gate warm start hands the previous solution to a new, target-specific fidelity landscape, re-optimizes there, and approaches the level set only as far as the penalty weight pulls it. On the held-out metric of the neural-network family maps~\cite{preti2022continuous,sauvage2022optimal}, Hermite interpolation between 16 RIPV anchors gives a mean infidelity of $2.2\times10^{-9}$ at unseen angles, against their $10^{-4}$ from $10^{2}$--$10^{4}$ fidelity-optimized anchors; the Hamiltonians and the dimension of the family differ, so the numbers are comparable in kind but not in absolute value (Sec.~\ref{sec:S-ref2728}).

\emph{Validity of the Magnus proxy.} The expansion is used only to define the constraints, at $\delta\to0$, and every infidelity we report is computed by exact propagation. A standard \emph{sufficient} condition for absolute convergence of the expansion is $\int_0^T \lVert \Hnrot(t)\rVert_2\, dt < \pi$ (Moan--Niesen)~\cite{blanes2009magnus}, with $\lVert\cdot\rVert_2$ the operator norm, which for $\Hn=\delta\sigma_z/2$ reads $|\delta|T<2\pi$ (Sec.~\ref{sec:S-magnus}). The bound is not tight, and our results do not rely on it. Against exact propagation, every scanned first-order pulse keeps the infidelity below $10^{-3}$ up to $|\delta|T=\dTcrossOne$, the second-order family up to \dTcrossTwo, and the half-sine only up to \dTcrossRef. The exact infidelity is set by the leading uncancelled order, $\delta^4$ or $\delta^6$, and it is this order that separates the families (Sec.~\ref{sec:S-noise-scan}).

\emph{Limitations.} On the control side, no amplitude, slew or fluence bound is imposed. The peak amplitudes stay at $\lesssim0.90$~rad/ns (Table~\ref{tab:S-pulse-metrics}), but whether a robust family survives a hardware bound has not been tested. On the noise side, only quasistatic noise is treated. Averaged over shots, it already acts as an incoherent error channel, and it is the low-frequency part of $1/f$ noise. Noise that varies within the gate time, such as the higher-frequency part of $1/f$ noise, would require filter-function-weighted components in the constraint vector (Sec.~\ref{sec:S-robustness}), which we have not computed, and Markovian relaxation is not included. On the scaling side, all evidence is for at most $p=14$ control parameters and for one-parameter gate families. A gate manifold with $D$ parameters, such as arbitrary single-qubit rotations ($D=3$), needs a $D$-dimensional family instead of a curve, and how the cost grows with $D$ and $p$ has not been studied. The two-qubit result, finally, is only a portability check. A tunable-coupler $XY$ interaction with noise on the frequency difference of the two qubits acts on the $\{|01\rangle,|10\rangle\}$ subspace exactly as the single-qubit model and leaves $|00\rangle$ and $|11\rangle$ unchanged (Sec.~\ref{sec:S-twoqubit}). The same pulses therefore drive the entangling $R_{XY}(\theta)$ family. Because the two unchanged states also enter the average gate fidelity, the two-qubit infidelity is, to leading order, $3/5$ times the single-qubit one. Leakage out of this subspace and noise acting outside it are not modeled, so this is not yet a robust two-qubit gate (Sec.~\ref{sec:S-twoqubit}). Evidence manifests and the availability of code and data are given in Sec.~\ref{sec:S-provenance}.

In summary, the robust controls of a gate family lie on one level set of the QCRL. Nothing in the procedure is specific to the cases shown here. One takes a pulse that has already been optimized to be robust for one gate, and RIPV varies it along this level set, so that the whole gate family follows from that single seed without further optimization. In the regime demonstrated, with unbounded model controls and quasistatic noise, RIPV makes a robust gate family well defined, because robustness, unlike fidelity, is one function on control space and can therefore be maintained while the gate changes. Bounded hardware controls and non-quasistatic noise remain to be shown.

\begin{acknowledgments}
This work was supported by the Science, Technology and Innovation Commission of Shenzhen Municipality (JCYJ20170412152620376, KYTDPT20181011104202253), and the Shenzhen Science and Technology Program (KQTD20200820113010023).
\end{acknowledgments}

\bibliography{ref}
\bibliographystyle{apsrev4-1}

\end{document}


\title{Supplementary Materials for: Robustness Level Sets for Parametric Quantum Gate Synthesis}
\author{Huiqi Xue}
\affiliation{International Quantum Academy, Shenzhen 518048, China}
\author{Xiu-Hao Deng}
\email{dengxiuhao@iqasz.cn}
\affiliation{International Quantum Academy, Shenzhen 518048, China}
\affiliation{Shenzhen Branch, Hefei National Laboratory, Shenzhen, 518048, China.}

\maketitle

\section{Quantum control landscape and the robustness landscape}
\label{sec:S-robustness}
\label{sec:S-qcl}
A quantum control landscape (QCL) is the graph of the objective function
\begin{align*}
J_{\fid} : \vecA \mapsto \fid \big(U(\vecA), \allowbreak \objgate\big) \:,
\end{align*}
where \(\objgate\) is the objective unitary gate, \(U(\vecA)\) the propagator generated by the control parameters \(\vecA\) in a fixed control ansatz, and \(\fid\) the average gate fidelity
\begin{equation}
  \label{eq:sfig-fidelity}
  \fid_{\text{avg}} = \frac{\operatorname{Tr}(M M^\dagger) + \left| \operatorname{Tr}(M) \right|^2}{d(d+1)} \:, \qquad M = U(\vecA) \objgate^\dagger .
\end{equation}
The landscape is defined by the objective gate: writing it as \(\JF{\objgate}(\vecA)\), a parametric family \(\objgate(\theta)\) gives one landscape per value of \(\theta\), and the conventional practice is one optimization per value of \(\theta\). The fidelity functional is continuous in \(\theta\), so the family of landscapes deforms continuously with the gate and the optima of neighbouring gates are neighbours in control space, provided they map to close enough gates. The deformation, however, is not a translation: a highly non-linear landscape twists and entangles as \(\theta\) changes, so following an optimum across a continuum of landscapes needs very complicated mathematics (a homotopy-theoretic description is possible but unwieldy), which is neither straightforward nor numerically simple, and it gives no simple numerical handle on how close neighbouring optima are, that is, on whether one may interpolate between them. Other figures of merit (robustness, bandwidth, gate time) are often added to the objective, but as long as the fidelity is part of it the landscape remains tied to one target gate.

To move beyond a single target gate we propose the quantum control robustness landscape (QCRL): the graph of a robustness function over the control parameters \(\vecA\), where robustness is defined \emph{independently of the objective gate} as the similarity between an implemented unitary and its noisy version. Under this definition the robust controls of different objective gates lie in the same level set of the QCRL: all gates of a family are treated in one landscape without changing the objective, and instead of optimizing anew for each gate, a program varies the control parameters of one optimized pulse while maintaining its robustness, i.e.\ while staying in that level set.

Throughout this paper the total Hamiltonian is
\begin{align*}
  H = \Hs + \Hc(\vecA) + \Hn \:,
\end{align*}
with \(\Hs\) the static system Hamiltonian, \(\Hc\) the control and \(\Hn\) the noise Hamiltonian (time dependence omitted). We write \( U^H(t) \) for the propagator generated by a Hamiltonian \( H \) over \([0, t]\). The unitary implemented by \(\vecA\) is \(\Usc = U^{\Hs + \Hc(\vecA)}\) and its noisy version \(\Uscn = U^{\Hs + \Hc(\vecA) + \Hn}\); the robustness of \(\vecA\) is a similarity between these two unitaries.

\begin{definition}[Integral robustness]
  \label{def:integral-rob}
  The robustness of a control \(\vecA\) is
  \begin{align}
    \label{eq:integral-robustness}
    & \robness(\vecA)
    := \int_{ \mathrlap{ \raisebox{-0ex}{\(_{H_\text{n} \in {\mathcal{H}_\text{n}}^{[0,T]}}\)} } } \qquad
    \fid\big(\Usc(T), \Uscn(T)\big) \, p(\Hn) \dd{\Hn} \:,
  \end{align}
  the fidelity between the noisy and noiseless propagators integrated over the noise Hamiltonian \(\Hn\).
\end{definition}

The integral robustness is elegant but expensive. Assuming the noise small compared with the control, we work instead in the interaction picture of \(\Usc\), where the propagator
\begin{align*}
  \Uerr(t)
  = U^{\Hnrot(\tau)}(t)
  = U^{\Usc^\dagger \Hn \Usc}(t)
\end{align*}
is the \emph{error propagator}. It contains only the error accumulated during the controlled evolution. For quasistatic noise its Magnus expansion is
\begin{align}
  \label{eq:S-magnus}
  \Uerr(T)
  = & \exp \left(
  - i \delta M_1(T) - \frac{1}{2} \delta^2 M_2(T) + O(\delta^3)
  \right) \,,
\end{align}
with \(M_n\) the Magnus terms (matrix integrals and commutators), the \(n\)th-order susceptibilities, and \(\delta\) the noise strength.

\begin{definition}
  \label{def:asymptotic-rob}
  The dimensionless \(n\)th-order susceptibility of a control \(\vecA\) is
  \begin{equation}
    \label{eq:suscep-def}
    \Sn{n}(\vecA) = \frac{\norm{ M_n(T) }_\text{F}}{T^n} ,
  \end{equation}
  where \(M_n(T)\) is the \(n\)th-order Magnus term (\(n\) is a superscript, not a component).
\end{definition}

Since each \(M_n(T)\) is an \(n\)-fold integral on \([0,T]\), the smaller \(\Sn{n}\) is compared to \(1\), the more robust the pulse. We refer to the cost function \(J_{\Sn{n}}(\vecA) = \Sn{n}(\vecA)\) as the ``QCRL''; similarity of \(\Usc(T)\) and \(\Uscn(T)\) up to order \(N\) requires \(\Sn{n} \approx 0\) for all \(n\le N\).

\subsection{Exact formulation: Hermitian error generators and the constraint vector}
\label{sec:S-robustness-exact}

The scalar \(\Sn{n}\) is convenient for display, but it is not the object that RIPV maintains: a norm is not differentiable at its own zero, and the squared norm has a vanishing gradient there, so neither provides a regular defining equation for the level set. We therefore work with the \emph{components} of the Magnus terms. These are regular where the norm is not: in the sine-window chart every \(m_{n,a}\) below is a real-analytic function of \(\vecA\) whose gradient is the analytic Jacobian used throughout, and on the level set \(J_C\) is finite and, as computed, of full rank \(r\) along every reported family (Secs.~\ref{sec:S-r1}, \ref{sec:S-r2}, \ref{sec:S-xyz}).

Write the noise operator as \(\Hn = \delta \hat V\) and let \(\widetilde V(t) = \Usc^\dagger(t)\, \hat V\, \Usc(t)\) be its toggling-frame image. We define Hermitian coefficients \(K_n\) through the logarithm of the error propagator,
\begin{equation}
  \label{eq:sfig-hermitian-log}
  \log \Uerr(T)
  = -i\left[\delta K_1 + \delta^2 K_2 + O(\delta^3)\right],
\end{equation}
so that \(K_1 = M_1(T)\), \(K_2 = -\tfrac{i}{2} M_2(T)\), and explicitly
\begin{align}
  \label{eq:sfig-k1}
  K_1 &= \int_0^T \widetilde V(t_1)\,\dd{t_1},\\
  \label{eq:sfig-k2}
  K_2 &= -\frac{i}{2}\int_0^T \dd{t_1}\int_0^{t_1}\dd{t_2}\,
  [\widetilde V(t_1),\widetilde V(t_2)].
\end{align}
For a \(d\)-dimensional generator we remove the identity component, which only contributes a global phase and does not affect \(\fid_\text{avg}\),
\begin{equation}
  \label{eq:sfig-trace-removal}
  \overline K_n = K_n - \frac{\operatorname{Tr}K_n}{d}\, I_d ,
\end{equation}
and expand in the orthonormal traceless Hermitian basis \(B_a = \sigma_a/\sqrt{2}\), \(\operatorname{Tr}(B_a B_b) = \delta_{ab}\), to obtain dimensionless real components
\begin{equation}
  \label{eq:sfig-vector-components}
  m_{n,a}(\vecA) = T^{-n}\operatorname{Tr}\!\left[B_a \overline K_n(\vecA)\right],
  \qquad a \in \{x,y,z\}.
\end{equation}
With this normalisation \(\Sn{1} = \big(\sum_a m_{1,a}^2\big)^{1/2}\) and \(\Sn{2} = 2\big(\sum_a m_{2,a}^2\big)^{1/2}\) for traceless \(K_n\), so the display quantity and the components carry the same information; the difference is only in how the level set is described. We use the Frobenius norm because it fixes the average gate fidelity: if \(K_1,\dots,K_{n-1}\) vanish, Eq.~\eqref{eq:sfig-fidelity} gives \(1-\fid_\text{avg}=\delta^{2n}\lVert\overline K_n\rVert_\text{F}^2/(d+1)\) at leading order, which for \(n=1\) is \((\delta T)^2[\Sn{1}]^2/(d+1)\).

For the single-control model used in the main text, \(\Hc = \Omega(t)\sigma_x/2\) and \(\Hn = \delta\sigma_z/2\), the accumulated angle \(\vartheta(t) = \int_0^t \Omega(s)\dd{s}\) gives
\begin{align}
  \label{eq:sfig-single-control-k1}
  K_1 &= \frac{1}{2}\int_0^T
  [\sin\vartheta(t)\,\sigma_y + \cos\vartheta(t)\,\sigma_z]\,\dd{t},\\
  \label{eq:sfig-single-control-k2}
  K_2 &= \frac{\sigma_x}{4}\int_0^T \dd{t_1}\int_0^{t_1}\dd{t_2}\,
  \sin[\vartheta(t_1)-\vartheta(t_2)] .
\end{align}
Thus the first-order generator lives in the \(y\)--\(z\) plane orthogonal to the control and the second-order generator is purely along \(x\). The active constraint vector is therefore
\begin{equation}
  \label{eq:sfig-active-vector}
  C(\vecA) =
  \begin{bmatrix} m_{1,y}(\vecA)\\ m_{1,z}(\vecA)\\ m_{2,x}(\vecA)\end{bmatrix}
  \equiv
  \begin{bmatrix}\text{K1-Y}\\ \text{K1-Z}\\ \text{K2-X}\end{bmatrix},
\end{equation}
and the exactly robust pulses form the level set \(\mathcal Z = \{\vecA : C(\vecA) = 0\}\) (or its first two components for first-order robustness only). A numerical point is accepted as lying on \(\mathcal Z\) when \(\|C(\vecA)\|_2 \le 10^{-10}\); it is an approximate point of the level set, not an algebraically exact zero. Equations~\eqref{eq:sfig-k2} and \eqref{eq:sfig-single-control-k2} fix the sign and factor conventions used throughout.

\emph{Local dimension.} Let \(J_C = D_{\vecA} C\) be the \(m\times p\) Jacobian (\(m = 3\), \(p = 7\) here). Where \(J_C\) has locally constant rank \(r\), the constant-rank theorem gives \(\mathcal Z\) the structure of a smooth manifold of dimension \(p - r\) near that point. In all runs the computed rank is \(r = 3\) (or \(r = 2\) for first-order-only constraints), so the level set \(\mathcal Z\) is locally four-dimensional (five-dimensional) inside the seven-parameter chart. The row space of \(J_C\) (the span of the constraint gradients) is its normal space and the null space \(\ker J_C\) its tangent space; the gate angle is a function on the level set, and its slices \(\mathcal Z_\theta = \mathcal Z \cap \{\theta = \text{const}\}\) are \((p-r-1)\)-dimensional slices, ``all robust pulses of angle \(\theta\)''. This dimension count is local; it says nothing by itself about the global shape or connectivity of \(\mathcal Z\), which we address only numerically (Secs.~\ref{sec:S-r1}, \ref{sec:S-r2}).

\emph{Frobenius versus operator norm.} For a matrix of rank \(r\), \(\lVert M \rVert_2 \le \lVert M \rVert_\text{F} \le \sqrt{r}\, \lVert M \rVert_2\), so the level set \(\Sn{n}=0\) does not depend on the choice of norm: \(\|M_n\|_\text{F} = 0\) if and only if \(\|M_n\|_2 = 0\) if and only if every component \(m_{n,a}\) vanishes. This is the only norm property the method relies on, since RIPV tracks \(C(\vecA) = 0\); we do not claim that the two norms give landscapes of the same shape away from the common level set.

\emph{Beyond quasistatic noise.} For noise with spectral density \(S(\omega)\) the quasistatic row \(m_{1,a}\) generalises to filter-function-weighted components \(m_{1,a}(\omega_k)=T^{-1}\!\int_0^T \operatorname{Tr}[B_a\widetilde V(t)]\,e^{i\omega_k t}\,dt\) at retained frequencies \(\omega_k\); each retained bin adds two real rows (real and imaginary parts) per Pauli component to \(J_C\) and lowers the null-space dimension accordingly, at the cost of one Fourier transform per component per step. No such family is computed here.

\section{Pulse parametrization}
\label{sec:S-pulse}
In this work, each pulse \(\Omega(t)\) is parameterized by a \((2n+1)\)-dimensional vector \(\vecA = (a_0, \allowbreak a_1, \allowbreak \dots, \allowbreak a_n, \allowbreak \varphi_1, \allowbreak \dots, \allowbreak \varphi_n)\) as
\begin{align}
  \label{eq:pulse-parametrization}
  \Omega(t; \vecA) = \sin(\pi\tilde{t}) \left(
    a_0 + \sum_{k=1}^{n} a_k \cos (2\pi k \tilde{t} + \varphi_k)
  \right) \:,
\end{align}
where \(\tilde{t} = t/T\) is time normalized by gate time \(T = 50\nanosec\). The amplitudes \(a_k\) are in \(\mathrm{rad}\,\mathrm{ns}^{-1}\) and the phases are dimensionless. We denote the pulse that implements \(R_x(\theta)\) as \(\Omega_\theta(t)\), its parametrization as \(\Omega_\theta(t; \vecA_\theta)\).

A single chart is used throughout: \(n = 3\), \(p = 7\) (and \(2\times 7 = 14\) for the dual-control family of Sec.~\ref{sec:S-xyz}). The seed is
\(\vecA_0 = (0.042, -0.290, -0.765, -0.274, 0.003, 0.003, 0.003)\)
obtained from \(R_{\text{ex;}\perp}^{2\pi}\) of Ref.~\cite{haiUniversalRobustQuantum2023} by dropping the \(k = 4\) harmonic (the dropped coefficient is below \(10^{-2}\)); the seed is then corrected once onto \(C = 0\) before RIPV starts. Peak and RMS amplitude, pulse area and bandwidth of the seed, the half-sine reference and every family are collected in Table~\ref{tab:S-pulse-metrics}. Constraints and Jacobians are evaluated on a fixed time grid; exact propagation for validation uses an independent integrator converged to \(10^{-10}\).

\begin{table}[t]
  \footnotesize
  \centering
  \caption{Amplitude and bandwidth of the pulses shown. Peak $= \max_t|\Omega|$, RMS $= [T^{-1}\!\int_0^T\Omega^2\dd t]^{1/2}$, area $= \int_0^T|\Omega|\dd t$, and $f_{99}$ the frequency below which $99\%$ of the spectral energy of $\Omega(t)$ on $[0,T]$ lies. Family entries are min / median / max; $\theta_{\max}$ is the angle of the largest peak. Chart pulses contain frequencies up to $(n+\tfrac12)/T = 70$\,MHz ($n=3$); $f_{99}$ exceeds this only through the $T$-window tails. Two-control family: $|\Omega| = (\Omega_x^2+\Omega_y^2)^{1/2}$. No bound was imposed on any of these quantities.}
  \label{tab:S-pulse-metrics}
  \begin{tabular}{lrcccc}
    \hline
    Pulse & $N$ & Peak (rad\,ns$^{-1}$) & RMS (rad\,ns$^{-1}$) & Area (rad) & $f_{99}$ (MHz); $\theta_{\max}$ \\
    \hline
    Seed $\vecA_{2\pi}$ (corrected) & 1 & 0.57 & 0.29 & 11.56 & 82; -- \\
    Half-sine reference $\Omega_{\max}\sin(\pi t/T)$ & 1 & 0.20 & 0.14 & 6.28 & 24; -- \\
    $K_1$-only family & 629 & 0.55 / 0.59 / 0.89 & 0.28 / 0.34 / 0.52 & 11.35 / 14.54 / 22.48 & 76 / 80 / 82; $\theta_{\max} = 1.11$ \\
    $K_1{+}K_2$ family & 2566 & 0.58 / 0.66 / 0.90 & 0.30 / 0.35 / 0.45 & 11.81 / 14.93 / 18.20 & 76 / 82 / 83; $\theta_{\max} = -0.00$ \\
    XYZ family, $\Omega_x$ & 266 & 0.27 / 0.50 / 0.68 & 0.16 / 0.19 / 0.32 & 5.29 / 7.68 / 14.22 & 64 / 83 / 98; $\theta_{\max} = 0.65$ \\
    XYZ family, $\Omega_y$ & 266 & 0.30 / 0.35 / 0.72 & 0.22 / 0.23 / 0.32 & 9.31 / 10.31 / 12.47 & 45 / 77 / 96; $\theta_{\max} = -0.05$ \\
    XYZ family, $|\Omega|$ & 266 & 0.34 / 0.52 / 0.82 & 0.27 / 0.30 / 0.41 & 12.34 / 14.23 / 18.90 & 79 / 99 / 137; $\theta_{\max} = -0.05$ \\
    \hline
  \end{tabular}
\end{table}

\section{RIPV algorithm}
\label{sec:S-algorithm}
\label{sec:S-procedure}

The robust controls of a parametric gate family \(\objgate(\theta)\) lie on one level set of the QCRL; traversing it is what produces the family, and we do it in three stages. (1)~\emph{Optimization} of one control \(\vecA_0\) that implements \(\objgate(\theta_0)\) with high fidelity and robustness, by maximizing a joint objective \(J = J_{\fid} - J_{\suscep}\) or by an empirical construction; in this paper the seed is taken from the literature~\cite{haiUniversalRobustQuantum2023} and re-validated by exact propagation. (2)~\emph{Variation} of \(\vecA\) along the level set of the QCRL, each step chosen so that only \(\theta\) changes in \(\objgate(\theta) = U(\vecA)\); \(\theta\) is read off the noiseless propagator (for \(R_x\), the pulse area \(\int_0^T\Omega\,\dd{t}\), not reduced modulo \(2\pi\)) and, with the corrector below, coincides with the requested \(\theta_{k+1} = \theta_k + \Delta\theta\) to \(10^{-10}\). The nontrivial requirement is that the robustness constraint is still satisfied at every recorded point, which the corrector enforces. (3)~\emph{Interpolation} of the recorded \((\theta, \vecA_\theta)\) into a continuous control map \(\vecA(\theta)\); since interpolated pulses are not themselves corrected, this stage is verified separately (Sec.~\ref{sec:S-branch-continuity}). Only stage~1 is an optimization; the traditional QCL paradigm would repeat it for every \(\theta\).

\emph{Variation, not optimization.} Traversing a level set is not an optimization and cannot naturally be formulated as one: the goal is not to optimize anything but to vary the solution. An optimizer seeks the optimal point and keeps only its final iterate; the variation seeks the set of solutions that share the constraint values (here, robustness) of the beginning solution, regardless of optimality, and keeps every intermediate point, each one slice of the family, as in the numerical solution of a differential equation (Sec.~\ref{sec:S-branch-continuity}). The role of the constraints is reversed accordingly: in an optimization they are bounds that obstruct the objective; in the variation, that they remain unchanged \emph{is} the objective. The variation step is thus the orthogonal counterpart of gradient descent: one maintains a quantity and moves perpendicular to its gradient, the other maximizes a quantity and moves along it.

Stage 2 is the robustness-invariant pulse variation (RIPV). It follows the principles of the D-MORPH algorithm~\cite{rothmanExploringLevelSets2006} and its unitary extension~\cite{dominyExploringFamiliesQuantum2008} and is an instance of constrained predictor--corrector continuation~\cite{allgower_georg_2003}; no new generic continuation theorem is claimed, and what differs from those uses is the function whose level set is traversed, a target-independent robustness rather than a property of one target. In the language of Sec.~\ref{sec:S-robustness-exact}: the robust pulses form the level set \(\mathcal Z\), a smooth submanifold, the gate angle is a function on it, and one RIPV step walks from the slice \(\mathcal Z_\theta\) to the slice \(\mathcal Z_{\theta+\Delta\theta}\) in two moves, a straight predictor step along the tangent plane of the level set in the direction in which \(\theta\) grows fastest, and a Newton corrector that drops the point back onto the level set at the requested angle.

In general, a pulse might drive some unwanted rotations \(\phi_j\) in the form
\begin{equation*}
    U(\vecA) = \exp \left[ -\frac{i}{2} \left( \theta(\vecA) \sigma_\text{ideal} + \sum_{j=1}^{J} \phi_j \sigma_j \right) \right],
\end{equation*}
where \( \theta(\vecA) \sigma_\text{ideal}\) encodes the desired gate operation, whereas the sum \(\sum_j \phi_j \sigma_j\) captures spurious rotations along undesired axes due to control imperfections. For the single-control \(\sigma_x\) model there are no unwanted rotations (\(U(\vecA) = R_x[\theta(\vecA)]\) exactly, with \(\theta = \int\Omega\)); for the dual-control model of Sec.~\ref{sec:S-xyz} the \(\phi_j\) are treated as additional constraint components.

\subsection{Predictor--corrector algorithm on the constraint vector}
\label{sec:S-algorithm-corrected}
\label{sec:S-legacy}
\label{sec:S-algorithm-legacy}

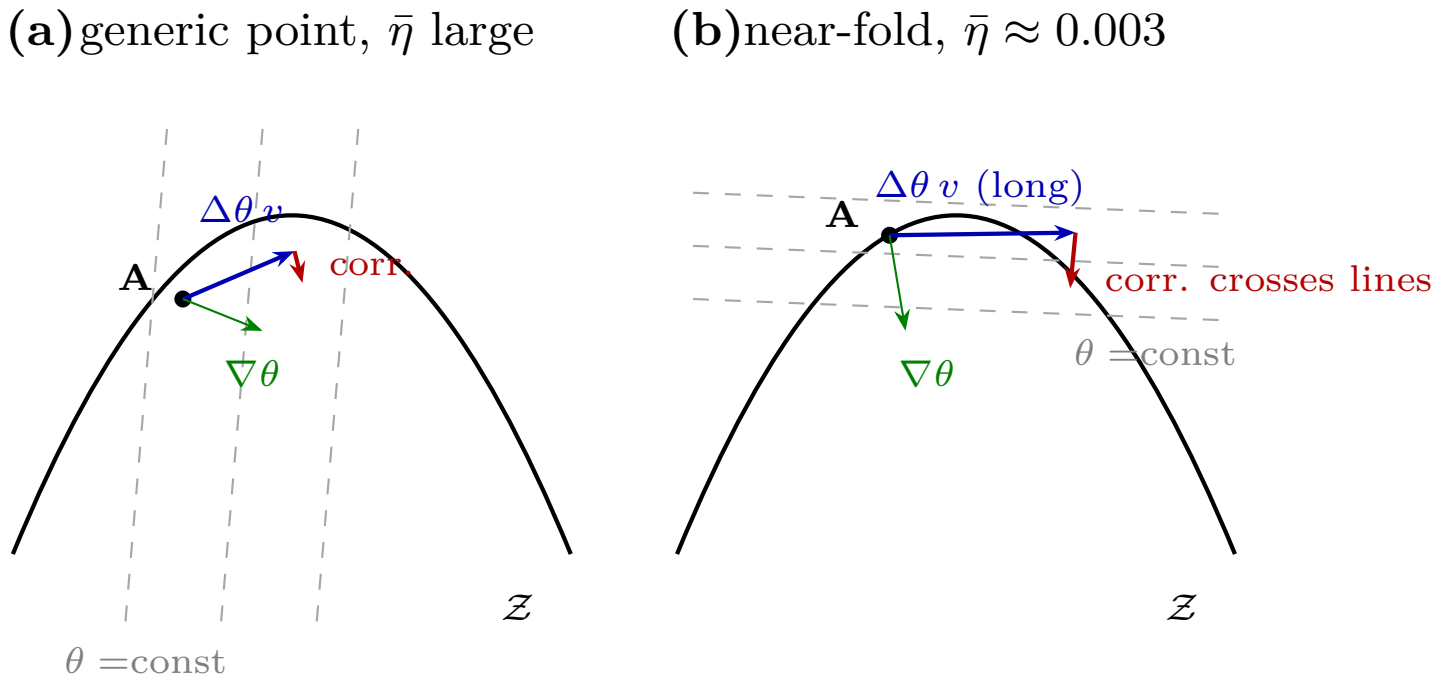
\begin{figure}[t]
  \centering
  \begin{tikzpicture}[x=1pt,y=1pt,>={Stealth[length=4pt]}]
    \begin{scope}
      \node[anchor=west,font=\small\bfseries] at (0,118) {(a)};
      \node[anchor=west,font=\small] at (14,118) {generic point, \(\bar\eta\) large};
      \draw[thick] (5,20) .. controls (40,105) and (75,105) .. (110,20);
      \node[font=\scriptsize] at (100,10) {\(\mathcal Z\)};
      \foreach \x in {30,48,66} { \draw[gray!70,dashed] (\x+4,100) -- (\x-4,5); }
      \node[font=\scriptsize,gray] at (30,0) {\(\theta=\)const};
      \fill (37,68) circle (1.6); \node[font=\scriptsize,anchor=east] at (35,72) {\(\vecA\)};
      \draw[->,thick,blue!70!black] (37,68) -- (58,77); \node[font=\scriptsize,blue!70!black,anchor=south] at (48,79) {\(\Delta\theta\,v\)};
      \draw[->,thick,red!70!black] (58,77) -- (59.5,71); \node[font=\scriptsize,red!70!black,anchor=west] at (61,74) {corr.};
      \draw[->,green!50!black] (37,68) -- (52,62); \node[font=\scriptsize,green!50!black,anchor=north] at (50,60) {\(\nabla\theta\)};
    \end{scope}
    \begin{scope}[xshift=125pt]
      \node[anchor=west,font=\small\bfseries] at (0,118) {(b)};
      \node[anchor=west,font=\small] at (14,118) {near-fold, \(\bar\eta\approx0.003\)};
      \draw[thick] (5,20) .. controls (40,105) and (75,105) .. (110,20);
      \node[font=\scriptsize] at (100,10) {\(\mathcal Z\)};
      \foreach \y in {66,76,86} { \draw[gray!70,dashed] (8,\y+2) -- (108,\y-2); }
      \node[font=\scriptsize,gray] at (95,58) {\(\theta=\)const};
      \fill (45,80) circle (1.6); \node[font=\scriptsize,anchor=east] at (43,84) {\(\vecA\)};
      \draw[->,thick,blue!70!black] (45,80) -- (80,80.5); \node[font=\scriptsize,blue!70!black,anchor=south] at (62,82) {\(\Delta\theta\,v\) (long)};
      \draw[->,thick,red!70!black] (80,80.5) -- (79,70); \node[font=\scriptsize,red!70!black,anchor=west] at (82,72) {corr. crosses lines};
      \draw[->,green!50!black] (45,80) -- (48,62); \node[font=\scriptsize,green!50!black,anchor=north] at (52,60) {\(\nabla\theta\)};
    \end{scope}
  \end{tikzpicture}
  \caption{One RIPV step in a two-dimensional cartoon: the level set \(\mathcal Z\) is drawn as a curve, the slices \(\mathcal Z_\theta\) as its intersections with the level lines of \(\theta\) (dashed). The predictor (blue) is the projection of \(\nabla\theta\) (green) onto the tangent line, rescaled to unit angle rate; the corrector (red) returns to the curve. (a) Generic point: the level lines cross the curve transversally, the predictor step is short and the normal correction changes \(\theta\) negligibly. (b) Near-fold: the level lines are almost tangent to the curve, \(\nabla\theta\) is almost normal to it, the predictor step is long (\(|\Delta\theta|/\eta\)) and a short normal correction crosses several level lines, so a corrector blind to \(\theta\) can move the angle by more than the step. The corrector of Eq.~\eqref{eq:sfig-locked-newton} aims at the intersection of the curve with the requested level line and removes the effect.}
  \label{fig:S-nearfold}
\end{figure}

The algorithm holds the vector level set \(C(\vecA) = 0\) of Eq.~\eqref{eq:sfig-active-vector} with a predictor and a Newton corrector. The unknown is the chart vector \(\vecA \in \mathbb R^{p}\); two functions of \(\vecA\) matter, the gate angle \(\theta(\vecA)\) with analytic gradient \(q = \nabla\theta\), and the constraint vector \(C(\vecA) \in \mathbb R^{m}\) (\(m = 2\) for first order, \(m = 3\) for first plus second order; the two orders are two separate problems, and the second-order level set is a subset of the first-order one). Sweeping the family means stepping from one slice \(\mathcal Z_\theta\) to the next along \(\mathcal Z\); Fig.~\ref{fig:S-nearfold} sketches one step.

\emph{(1) Tangent and normal spaces.} At an accepted point a singular-value decomposition of the Jacobian \(J_C = U\Sigma V^{T}\) separates the right singular vectors of the \(r\) non-zero singular values, which span the normal space of \(\mathcal Z\), from the remaining \(p-r\), collected in \(N\), which span its tangent plane; \(N N^{T}\) is the orthogonal projector onto the tangent plane. A step is rejected if full row rank is absent or if the rank changes across the correction: a rank change means the level set has a singular point there, and the tangent plane is not defined.

\emph{(2) Predictor: the gradient of \(\theta\) on the level set.} The predictor direction is the minimum-norm vector in the tangent plane with unit target speed,
\begin{equation}
  \label{eq:sfig-nullity-aware-predictor}
  \eta = \|N^{T} q\|_2,\qquad
  v = \frac{N N^{T} q}{\eta^2},\qquad
  J_C v = 0,\quad q^{T} v = 1 .
\end{equation}
\(N N^{T} q\) is the projection of the angle gradient onto the tangent plane, that is, the gradient of \(\theta\) \emph{restricted to the level set} (its Riemannian gradient in the Euclidean metric of the chart): the direction along \(\mathcal Z\) in which the angle grows fastest, orthogonal to the slice \(\mathcal Z_\theta\). Dividing by \(\eta^2\) rescales it so that \(\theta\) advances at unit rate; among all tangent directions with unit rate it is the shortest, and the other \(p-r-1\) tangent freedoms (moving within the slice, i.e.\ changing the pulse without changing either the angle or the robustness) are set to zero. \(\eta\) is the length of the tangential part of \(\nabla\theta\); the predictor step in parameter space is \(|\Delta\theta|/\eta\), so a small \(\eta\) means that \(\theta\) varies slowly along the level set, and \(\eta \to 0\) would be a fold of \(\mathcal Z\) with respect to \(\theta\), where pseudo-arclength continuation~\cite{dickson2006condition} would take over; none occurred in any reported run. For a requested signed step \(\Delta\theta\) the predictor is \(\vecA_\text{p} = \vecA + \Delta\theta\, v\), a straight step along the tangent plane; it misses the curved level set by \(O(\Delta\theta^2)\), and a tangent-only walk would leave the level set with an error that accumulates with distance. The corrector exists for that reason.

\emph{(3) Corrector: back onto the level set at the requested angle.} The corrector, a damped Newton iteration, then returns the point to the level set \emph{and} to the requested angle. It applies the least-norm update of
\begin{equation}
  \label{eq:sfig-locked-newton}
  \begin{bmatrix} J_C \\ q^{T} \end{bmatrix}\Delta\vecA_\text{c}
  = \begin{bmatrix} -C(\vecA_\text{p}) \\ \theta_\text{req} - \theta(\vecA_\text{p}) \end{bmatrix},
  \qquad \theta_\text{req} = \theta + \Delta\theta ,
\end{equation}
iterated until \(\|C\|_2 \le 10^{-10}\) and \(|\theta - \theta_\text{req}| \le 10^{-10}\). Each update is damped by backtracking: the factor \(\alpha\) of Algorithm~\ref{alg:ripv} starts at \(1\) and is halved until the residual of Eq.~\eqref{eq:sfig-locked-newton} falls by at least the factor \(1-10^{-4}\alpha\), down to \(\alpha=2^{-10}\); if no such \(\alpha\) exists, the step is rejected. The \(m\) constraint rows pull the point back onto \(\mathcal Z\); the additional row pins the angle, so the corrector converges to the nearest point of the \emph{slice} \(\mathcal Z_{\theta_\text{req}}\), not merely of \(\mathcal Z\). Every accepted point therefore lies on the level set at exactly its nominal angle \(\theta_k = \theta_0 + k\Delta\theta\), and a sweep is monotone in \(\theta\) by construction. A step that fails the residual, angle or rank checks is halved and retried.

\emph{Why the angle is locked in the corrector.} Picture \(\mathcal Z\) as a curve in a plane and the level lines of \(\theta\) as a family of lines (Fig.~\ref{fig:S-nearfold}). At a generic point the level lines cross the curve transversally: a short tangent step changes \(\theta\) by the requested amount, and the small normal correction back to the curve crosses no level line to speak of. Near a point where a level line is almost tangent to the curve, a near-fold (Fig.~\ref{fig:S-nearfold}b), \(\nabla\theta\) is almost normal to it: the angle changes slowly along the curve, so the predictor must walk far, and it changes quickly off the curve, so even a short normal correction crosses several level lines. On the second-order level set this happens at \(\theta = 1.972\,\rad\), where \(\bar\eta = \|N^{T}q\|/\|q\| = 0.0027\), i.e.\ only \(0.27\%\) of the length of \(\nabla\theta\) lies along \(\mathcal Z\) and \(\|\nabla\theta\| = 33.6\): a normal displacement of only \(3\times10^{-4}\) in parameter space already changes \(\theta\) by a full \(0.01\,\rad\) step, so a corrector that solves the constraint rows alone (plain Newton, which returns to the nearest point of \(\mathcal Z\) and leaves \(\theta\) free) can undo the predictor's progress or carry the angle past the previous point. The corrector aims at the intersection of the curve with the next level line instead of at the curve alone, so this cannot happen. The same geometry is where a coarse sweep accrues its discretisation error from the continuous family (Sec.~\ref{sec:S-branch-continuity}). A genuine fold (\(\eta = 0\)) never occurs in our data.

Algorithm~\ref{alg:ripv} summarises one step.

\begin{algorithm}[t]
  \caption{One RIPV step (predictor, then corrector). Input: accepted \(\vecA\) at angle \(\theta\), signed step \(\Delta\theta\). Output: accepted \(\vecA'\) at \(\theta' = \theta + \Delta\theta\), or rejection.}
  \label{alg:ripv}
  Evaluate \(C(\vecA)\), \(J_C(\vecA)\), \(q = \nabla\theta(\vecA)\)\;
  SVD \(J_C = U\Sigma V^{T}\); \textbf{reject} if rank \(< m\)\;
  \(N \leftarrow\) right singular vectors of the null space (tangent plane of \(\mathcal Z\)); \(\eta \leftarrow \|N^{T} q\|\)\;
  \(v \leftarrow N N^{T} q / \eta^{2}\); \(\vecA_\text{p} \leftarrow \vecA + \Delta\theta\, v\) \tcp*{predictor: gradient of \(\theta\) on \(\mathcal Z\)}
  \(\theta_\text{req} \leftarrow \theta + \Delta\theta\)\;
  \While{\(\|C(\vecA_\text{p})\| > 10^{-10}\) or \(|\theta(\vecA_\text{p}) - \theta_\text{req}| > 10^{-10}\)}{
    solve \(\begin{bmatrix} J_C(\vecA_\text{p}) \\ q(\vecA_\text{p})^{T}\end{bmatrix}\Delta\vecA = \begin{bmatrix}-C(\vecA_\text{p})\\ \theta_\text{req}-\theta(\vecA_\text{p})\end{bmatrix}\) (least norm, damped)\;
    \(\vecA_\text{p} \leftarrow \vecA_\text{p} + \alpha\Delta\vecA\) \tcp*{corrector: back onto the slice \(\mathcal Z_{\theta_\text{req}}\)}
  }
  \textbf{reject} (halve \(\Delta\theta\) and retry) if the rank changed or the iteration did not converge\;
  \textbf{return} \(\vecA' = \vecA_\text{p}\), \(\theta' = \theta_\text{req}\)\;
\end{algorithm}

Per step the work is one constraint and Jacobian evaluation, one small SVD, and about one Newton iteration. No parameter or amplitude bounds were imposed in any reported run; amplitude, fluence, and bandwidth are recorded as descriptive quantities only. The families produced by this algorithm are reported in Secs.~\ref{sec:S-r1}, \ref{sec:S-r2} (single control, \(\sigma_z\) noise) and \ref{sec:S-xyz} (two controls, three-axis noise).

\section{First-order robust \texorpdfstring{\(R_x(\theta)\)}{Rx(theta)}}
\label{sec:S-r1}
In the first demonstration we show first-order robust pulses implementing \(R_x(\theta)\) with
\begin{align*}
  \Hc(t) & = \frac{\Omega(t)}{2} \sigma_x \\
  \Hn & = \frac{\delta}{2} \sigma_z \:,
\end{align*}
where \(\delta\) is a constant noise strength during the gate. (Noise strengths are quoted as the dimensionless action \(|\delta|T\), or as a percentage of the peak amplitude \(\Omega_{\max} = \max_t|\Omega(t)|\), \(\max_t|\vec\Omega(t)|\) for two controls.)

We take \(R_{\text{ex;}\perp}^{2\pi}\) of \cite{haiUniversalRobustQuantum2023}, which implements \(R_x(2\pi)\) robust against \(\sigma_z\) noise to second order, in the \(p = 7\) chart of Sec.~\ref{sec:S-pulse} as \(\vecA_{2\pi}\).
Starting from \(\Omega_{2\pi}(t)\) we use the RIPV algorithm of Sec.~\ref{sec:S-algorithm-corrected} to decrease the rotation angle \(\theta\) until it reaches \(0\), keeping the two first-order components \((m_{1,y}, m_{1,z})\) at zero (\(m = 2\) constraints, computed rank 2). The sweep accepted \(\Nkone\) pulses from \(\theta\approx2\pi\) down to \(0\), every point at its nominal angle, with smallest retained singular value of \(J_C\) equal to \(0.050\) along the whole sweep: the first-order level set is well behaved, and the angle gradient always has a sizeable component along it. The endpoint pulse (\(\theta \approx 0\)) differs from the seed by \(0.78\) in parameter distance; since \(R_x(0) = R_x(2\pi)\) in \(PU(2)\), the family returns to the same gate through a different pulse.

The robustness is visualized by quantum error evolution diagrams (QEED)~\cite{haiUniversalRobustQuantum2023}: the curve \(\vec r(t) = (m_{1,y}(t),\allowbreak\, m_{1,z}(t))/\sqrt2\), the projection of \(M_1(t)\) in Eq.~\eqref{eq:S-magnus} (upper limit \(T\) replaced by \(t\)) onto the directions perpendicular to the control. A closed curve, \(\vec r(T) = \vec r(0) = 0\), means \(K_1 = 0\) (first-order robust); zero signed area means \(K_2 = 0\) (second-order robust), since by Eq.~\eqref{eq:sfig-single-control-k2} \(m_{2,x}\) is proportional to \(\oint \vec r\times \dd{\vec r}\).

\xrautoref{figure}{fig:rob1_and_rob2} shows the QEEDs of the \(K_1\)-only family (\xrautoref{figure}{fig:rob1_qeed}), the pulses (\xrautoref{figure}{fig:rob1_pulses}) and the exact infidelity curves (\xrautoref{figure}{fig:rob1_noiseFid}); the \(K_1{+}K_2\) family occupies \xrautoref{figure}{fig:rob2_qeed}--\xrautoref{figure}{fig:rob2_noiseFid}. In every graph each colour is dedicated to one \(\theta\). The infidelity curves are plotted against the relative detuning \(\delta/\Omega_{\max} \in [0.01, 0.3]\) and are computed by exact propagation, not from the Magnus expansion, for every pulse of the family; the dashed black line is a non-robust reference pulse \(\Omega(t) = \Omega_{\max}\sin(\pi t/T)\). In \xrautoref{figure}{fig:rob1_qeed} all curves close at the origin (black dot), \(K_1 = 0\) for every \(\Omega_\theta(t)\), which is not the case for \(K_2\) since only \(K_1\) was constrained: the initial pulse \(\Omega_{2\pi}(t)\) is second-order robust (near-zero net area), and as the variation proceeds toward \(\theta \to 0\), \(|m_{2,x}|\) grows, leading to larger net areas and to an earlier rise of the infidelity in \xrautoref{figure}{fig:rob1_noiseFid}. The pulses of \xrautoref{figure}{fig:rob1_pulses} change continuously with \(\theta\) (consecutive pulses differ by at most a few \(10^{-2}\) in parameter norm), which is what permits interpolation between recorded pulses. In \xrautoref{figure}{fig:rob1_noiseFid} every pulse of the family keeps \(1-\fid_\text{avg}<10^{-3}\) up to a relative detuning of \(\plateauOne\); we call this largest \(\delta/\Omega_{\max}\) the \(10^{-3}\) plateau of the family. It is a consequence of \(K_1 = 0\) being held to \(10^{-10}\), in contrast with the reference pulse (\(\Sn{1} = 0.215\)), which shows near-linear growth in the log--log plot.

\subsection{The projection of Fig.~1(b)}
\label{sec:S-pca}
Fig.~1(b) of the main text draws the \(K_1\)-only family of this section as a curve on a surface over a plane. The \Nkone{} chart vectors are centred and projected on their two leading principal components, which carry \(87\%\) and \(12\%\) of the parameter variance. At each family point the residual susceptibility \(z = \lVert(m_{1,y}, m_{1,z})\rVert\) is evaluated for pulses moved off the family within this plane, perpendicular to the family curve, by an offset \(s\in[-0.06,0.06]\), with the five parameter directions orthogonal to the plane held fixed; no optimisation is involved, and the family runs where \(z=0\). No single plane holds a curve in seven dimensions: the hairpin near \(\theta \to 2\pi\) is a projection artefact where the seven-dimensional tangent leaves the plane, the seven-dimensional curve is smooth there, and every geometric statement of the paper (rank, residual, monotone angle) is evaluated in the chart and does not depend on the projection.

\section{Second-order robust \texorpdfstring{\(R_x(\theta)\)}{Rx(theta)}}
\label{sec:S-r2}
In the second demonstration we maintain both first- and second-order robustness, i.e.\ all three components of \(C(\vecA)\) in Eq.~\eqref{eq:sfig-active-vector}. We start from \(\vecA_{2\pi}\) as above and vary backwards to get \(\Omega_\theta(t)\) for \(\theta \in [0, 2\pi]\), changing only the sign of the requested step. Throughout, \(\theta\) is the pulse area, not reduced modulo \(2\pi\), so that \(R_x(0)\) and \(R_x(2\pi)\) are distinguished.

\emph{Full sweep.} The \(K_1{+}K_2\) sweep from the corrected seed accepted \(\Nktwo\) points from \(\theta\approx2\pi\) down to \(0\), every point at its nominal angle, with rank 3 throughout and smallest retained singular value \(0.023\), half that of the first-order sweep, reflecting the near-degeneracy of the \(K_2\) gradient with the \(K_1\) gradients close to \(\theta \to 0\); the near-fold of Sec.~\ref{sec:S-algorithm-corrected} lies on this level set only, and sweeps from five perturbed seeds are monotone from every seed. Its endpoint differs from the seed by \(0.98\) in parameter distance. This \(\Nktwo\)-point family is the second-order family of the main text, drawn in \xrautoref{figure}{fig:rob1_and_rob2}.

In \xrautoref{figure}{fig:rob2_qeed} the QEEDs close at the origin and maintain visually zero net area; quantitatively, all pulses satisfy \(|m_{1,y}|, |m_{1,z}|, |m_{2,x}| \le 10^{-10}\). In \xrautoref{figure}{fig:rob2_noiseFid} the second-order family keeps a much wider \(10^{-3}\) plateau than the first-order one (colour from orange to blue, since \(\theta\) decreases): the fidelity stays above \(0.999\) up to a relative detuning of \(\plateauTwo\), against near-linear log--log growth for the reference half-sine pulse (\(\Sn{1} = 0.215\), \(\Sn{2} = 0.051\)). Maintaining second-order robustness introduces convoluted error curves as the pulses vary toward \(\theta = 0\): to keep the net area zero while returning to the origin, the trajectories evolve into multi-loop patterns, discussed as a geometric constraint on closed zero-area curves in Sec.~\ref{sec:S-geometry}.

\section{First-order robust \texorpdfstring{\(R_x(\theta)\)}{Rx(theta)} under multi-axis noise}
\label{sec:S-xyz}
To suppress quasistatic noise from all three directions we need at least two orthogonal controls. We implement \(R_x(\theta)\) with
\begin{align*}
  \Hc(t) & = \frac{\Omega_x(t)}{2} \sigma_x + \frac{\Omega_y(t)}{2} \sigma_y \\
  \Hn & = \frac{1}{2}\left(\delta_x \sigma_x + \delta_y \sigma_y + \delta_z \sigma_z\right) \:,
\end{align*}
each pulse parametrized as \autoref{eq:pulse-parametrization}, \(\vec{\Omega}(t) = (\Omega_x(t), \Omega_y(t))\). With two controls the propagator is no longer a pure \(x\) rotation, so the unwanted rotations \(\phi_y, \phi_z\) of Sec.~\ref{sec:S-algorithm} are non-trivial, and the first-order generator has three components for each of the three noise directions. The constraint vector collects the nine components \(m^{(k)}_{1,a}\), \(k, a \in \{x,y,z\}\), of the three first-order generators together with \(\phi_y\) and \(\phi_z\); the target coordinate is \(\theta\) read from the noiseless propagator and continued along the sweep, not reduced modulo \(2\pi\). The seed \(\vec{\Omega}_\pi\) for \(R_x(\pi)\) is \(R_{1;\text{all}}^{\pi}\) of Ref.~\cite{haiUniversalRobustQuantum2023}.

\emph{Result.} The family was generated in the \(2\times7 = 14\)-parameter chart with eleven constraint rows: the nine first-order components \(m^{(k)}_{1,a}\), all of which are numerically non-zero and independent at the seed (none is structurally zero in the dual-control model), plus \(\phi_y\) and \(\phi_z\). The seed is corrected onto the level set and lands at \(\theta = 3.204\,\rad\), where the Jacobian has full rank 11 with smallest singular value \(0.041\), so the level set is locally three-dimensional (nullity 3) inside the fourteen-parameter chart: the level set \(\mathcal Z\) has three tangent directions, the slices \(\mathcal Z_\theta\) are two-dimensional, and RIPV follows one curve across them. Two sweeps from the landed seed, toward \(\theta = 0\) and toward \(2\pi\), accepted \(\XYZN\) points in total, each monotone in \(\theta\) and each at its nominal angle, covering \(\XYZrange\) of the target angle, with rank 11 and nullity 3 throughout, residual \(\le 10^{-10}\) and \(|\phi_y|, |\phi_z| \le 10^{-10}\). The controls are shown in \xrautoref{figure}{fig:3noise_pulses} (\(\Omega_x\)) and \xrautoref{figure}{fig:3noise_XYZnoiseFid} (\(\Omega_y\)), the constraint residual \(\|C\|_2\) along the sweep in \xrautoref{figure}{fig:3noise_S1_xyz}, and the infidelity from exact propagation under \(\sigma_x\), \(\sigma_y\), \(\sigma_z\) and isotropic noise in \xrautoref{figure}{fig:3noise_theta_yz}--\xrautoref{figure}{fig:3noise_iso} of the main text. By exact propagation over all \(\XYZN\) accepted points, the worst pulse of the family keeps \(1-\fid_\text{avg} < 10^{-3}\) up to a relative noise strength \(\delta_k/\Omega_{\max}\) of \(\XYZplateauX\) for \(\sigma_x\) noise, \(\XYZplateauY\) for \(\sigma_y\), \(\XYZplateauZ\) for \(\sigma_z\), and \(\XYZplateauIso\) for isotropic noise with all three components equal; the half-sine \(x\)-only reference gives \(0.75\%\), \(2.3\%\), \(2.3\%\) and \(0.64\%\) on the same grid. The worst-pulse infidelities at three checkpoint noise strengths and the plateaus at the landed seed alone are collected in Table~\ref{tab:S-xyz-checkpoints}. The worst pulses lie at small \(\theta \lesssim \pi/4\) on the sweep toward \(0\), with \(\sigma_x\) the weakest direction; since \(\|C\| \le 10^{-10}\) at every point, the narrowing is a property of the robust family near the identity and not of the algorithm.

\emph{Interpretation of the anisotropy.} We offer the following reading of the ordering \(\sigma_x < \sigma_y < \sigma_z\) of the plateaus; it is an interpretation, not a separate result. The family implements \(R_x(\theta)\), so the drive is dominated by \(\Omega_x\). Quasistatic \(\sigma_x\) noise commutes with that drive: in the toggling frame its first-order generator is not rotated, so it accumulates as a pure rotation-angle error, and the two-control ansatz can cancel it only through the auxiliary field \(\Omega_y\), which must tilt the rotation axis away from \(x\) and back without disturbing the target angle. \(\sigma_z\) and \(\sigma_y\) noise, by contrast, are rotated by the \(x\) drive and partially self-average along the trajectory, the more so the larger the accumulated angle; \(\sigma_z\) additionally is the axis around which the seed pulse was designed to be robust. Hence the \(\sigma_z\) plateau is widest and the \(\sigma_x\) plateau narrowest, and the \(\sigma_x\) plateau is narrowest at small \(\theta\), where there is the least rotation over which any error can average.

\begin{table}[t]
  \caption{Dual-control family (\(\XYZN\) points): worst-pulse exact infidelity over the whole family at three checkpoint noise strengths (grid points \(0.0098\), \(0.020\), \(0.0525\)) for each noise axis, and the \(10^{-3}\) plateau at the landed seed alone. Family-wide plateaus are given in the text.}
  \label{tab:S-xyz-checkpoints}
  \begin{ruledtabular}
  \begin{tabular}{lcccc}
  noise axis & \(0.01\) & \(0.02\) & \(0.05\) & seed's \(10^{-3}\) plateau \\
  \hline
  \(\sigma_x\) & \(1.6\times10^{-5}\) & \(2.7\times10^{-4}\) & \(1.3\times10^{-2}\) & \XYZseedX \\
  \(\sigma_y\) & \(2.8\times10^{-6}\) & \(4.8\times10^{-5}\) & \(2.2\times10^{-3}\) & \XYZseedY \\
  \(\sigma_z\) & \(5.7\times10^{-7}\) & \(9.7\times10^{-6}\) & \(4.4\times10^{-4}\) & \XYZseedZ \\
  isotropic & -- & -- & -- & \XYZseedIso \\
  \end{tabular}
  \end{ruledtabular}
\end{table}

\section{Validity of the Magnus proxy: convergence bound and scan}
\label{sec:S-noise-scan}
\label{sec:S-magnus}

The QCRL coordinates (Eq.~\eqref{eq:suscep-def} and the components of Eq.~\eqref{eq:sfig-active-vector}) are meaningful only where the truncated Magnus expansion is a good approximation of the true integral robustness \(\robness(\vecA)\). In the toggling frame of the control Hamiltonian, \(\Uerr(T) = \exp(\sum_{k=1}^\infty \Omega_k(T))\) with \(\Omega_1 = -i\delta M_1\), \(\Omega_2 = -\tfrac12\delta^2 M_2\), etc. A standard \emph{sufficient} condition for absolute convergence of the series (Moan--Niesen)~\cite{blanes2009magnus} is
\begin{equation}
    \label{eq:moan-niesen}
    \int_0^T \lVert \Hnrot(t) \rVert_2\, \dd{t} < \pi .
\end{equation}
Because \(\Usc(t)\) is unitary, \(\lVert \Hnrot(t) \rVert_2 = \lVert \Hn \rVert_2\), and for \(\Hn = \delta\sigma_z/2\) with \(\lVert\sigma_z/2\rVert_2 = 1/2\) the integral is \(|\delta|T/2\), so the condition reads \(|\delta| T < 2\pi\) in terms of the noise action \(|\delta|T\) (the main text quotes the same bound in this normalisation). The expansion is used by the method only at the constraint, i.e.\ in the limit \(\delta \to 0\), where the condition holds trivially; the infidelity curves of Secs.~\ref{sec:S-r1}--\ref{sec:S-r2} extend to \(\delta/\Omega_{\max} = 0.3\), i.e.\ \(|\delta|T \approx 13.5\) for the largest-amplitude pulses, beyond the sufficient bound, and are computed by exact propagation without using the expansion at all. Equation~\eqref{eq:moan-niesen} is not a breakdown boundary and says nothing about the \emph{truncation} error of the two-term expansion at a given \(|\delta|T\). Where the truncated expansion actually stops describing the exact dynamics is therefore a numerical question, answered by the scan that follows.

We scanned the noise action \(|\delta|T\) from \(10^{-3}\) to \(\deltaTscanMax\) for twelve pulses of each family, equally spaced in index from \(\theta \approx 2\pi\) to \(\theta \approx 0\), and compared the exact noisy propagator \(\Uscn(T)\) with the order-1 truncated error propagator \(\Usc\exp(-i\delta K_1)\) and the order-2 truncated propagator \(\Usc\exp[-i(\delta K_1 + \delta^2 K_2)]\), the discrepancy being measured as the difference in \(1-\fid_\text{avg}\).

\begin{figure}[t]
  \centering
  \figvOnly{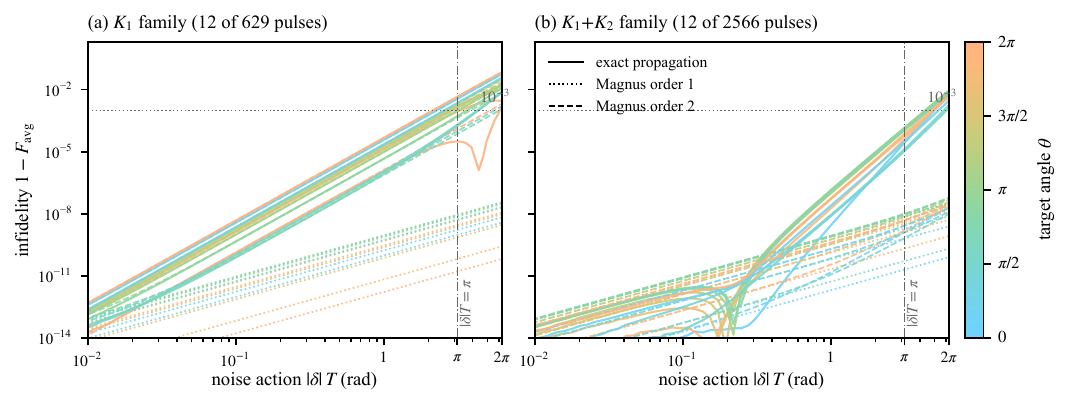}{width=\linewidth}
  \caption{Magnus-validity scan. For twelve pulses per family (colour: \(\theta\)), the infidelity from exact propagation \(1-\fid_\text{avg}\) (solid) compared with the infidelity of the truncated Magnus propagators at order 1 (dotted) and order 2 (dashed), versus the noise action \(|\delta|T\) from \(10^{-2}\) to \(2\pi\); (a) \(K_1\)-only family (\(\Nkone\) points), (b) \(K_1{+}K_2\) family (\(\Nktwo\) points). Vertical line: \(|\delta|T = \pi\); horizontal line: \(10^{-3}\). Because the constraints are satisfied to \(10^{-10}\), the order-1 proxies, and the order-2 proxy of the \(K_1{+}K_2\) family, stay below \(10^{-8}\) up to \(\pi\) (for the \(K_1\)-only family the order-2 proxy carries the uncancelled \(K_2\) and follows the exact curve), while the exact infidelity departs from the proxy beyond \(|\delta|T \approx 0.1\)--\(0.3\) and reaches \(10^{-4}\)--\(10^{-3}\) near \(\pi\).}
  \label{fig:S-noise-scan}
\end{figure}

Figure~\ref{fig:S-noise-scan} shows the result. For every scanned pulse of both families the order-1 proxy predicts an infidelity below \(10^{-8}\) up to \(|\delta|T \approx \pi\); for the \(K_1{+}K_2\) family the order-2 proxy behaves the same way, by construction: \(K_1 = K_2 = 0\) to \(10^{-10}\) leaves only the \(O(\delta^3)\) remainder. For the \(K_1\)-only family the order-2 proxy contains the uncancelled \(K_2\) and tracks the exact curve closely, while the order-1 proxy does not. The exact infidelity, by contrast, rises to \(10^{-4}\)--\(10^{-3}\) at \(|\delta|T = \pi\), so beyond a few radians of noise action the two-term expansion \emph{under}-estimates the error and the susceptibilities must be read as small-noise quantities. The Moan--Niesen bound \(|\delta|T < 2\pi\) is sufficient and not tight: nothing happens at \(\pi\) or \(2\pi\). Our interpretation (not a new result) is that the bound is a sufficient condition for convergence of the whole series, whereas the exact infidelity of a pulse on the level set is governed by the leading uncancelled order, \(\delta^{4}\) for the first-order family and \(\delta^{6}\) for the second-order one; these terms stay small until \(|\delta|T\) is of order unity to \(\pi\), which is why the proxy remains informative well past the point where the series bound stops applying. The infidelity curves of Secs.~\ref{sec:S-r1}--\ref{sec:S-r2}, computed by exact propagation, remain valid at all \(|\delta|T\).

The same scan places the noise ranges quoted in the main text on an absolute scale. The exact infidelity of every scanned \(K_1{+}K_2\) pulse stays below \(10^{-3}\) up to \(|\delta|T = 4.4\) and never reaches \(10^{-2}\) within \(2\pi\); for the \(K_1\)-only pulses the \(10^{-3}\) crossing lies between \(2.4\) and \(2\pi\); the non-robust half-sine reference crosses \(10^{-3}\) at \(|\delta|T = 0.28\). In the relative-detuning units of the main-text infidelity curves (exact propagation for every pulse of both families on a mixed log--linear grid of \(\delta/\Omega_{\max} \in [10^{-3}, 0.3]\)), the largest relative detuning at which \emph{every} pulse of the family has \(1-\fid_\text{avg} < 10^{-3}\) is \(\plateauOne\) for the \(K_1\)-only family and \(\plateauTwo\) for the \(K_1{+}K_2\) family, against \(\plateauRefPct\) for the reference pulse; the \(10^{-4}\) plateaus and the worst-pulse infidelities at four checkpoint detunings are collected in Table~\ref{tab:S-checkpoints}. The lines at \(1-\fid_\text{avg} = 10^{-3}\) and \(10^{-4}\) are customary reporting levels for gate error~\cite{fowlerSurfaceCodes2012,gaeblerHighFidelityUniversal2016}, not thresholds for coherent noise.

\begin{table}[t]
  \caption{Worst-pulse infidelity from exact propagation, \(\max_\theta(1-\fid_\text{avg})\) over the whole family at four checkpoint detunings, and the \(10^{-3}\) and \(10^{-4}\) plateaus (largest \(\delta/\Omega_{\max}\) at which every pulse is below \(10^{-3}\) and \(10^{-4}\)), on the mixed log--linear grid. Checkpoints are the grid points nearest the nominal value (\(0.0098\), \(0.0200\), \(0.0525\), \(0.0975\)).}
  \label{tab:S-checkpoints}
  \begin{ruledtabular}
  \begin{tabular}{lcccccc}
  family & \(0.01\) & \(0.02\) & \(0.05\) & \(0.1\) & plateau \(10^{-3}\) & plateau \(10^{-4}\) \\
  \hline
  \(K_1\)-only (\(\Nkone\)) & \(1.7\times10^{-6}\) & \(2.9\times10^{-5}\) & \(1.4\times10^{-3}\) & \(1.6\times10^{-2}\) & \(\plateauOne\) & \(2.7\%\) \\
  \(K_1{+}K_2\) (\(\Nktwo\)) & \(2.6\times10^{-10}\) & \(2.7\times10^{-8}\) & \(1.0\times10^{-5}\) & \(4.7\times10^{-4}\) & \(\plateauTwo\) & \(7.5\%\) \\
  half-sine reference & \(1.4\times10^{-4}\) & \(6.0\times10^{-4}\) & \(4.2\times10^{-3}\) & \(1.5\times10^{-2}\) & \(\plateauRefPct\) & \(0.75\%\) \\
  \end{tabular}
  \end{ruledtabular}
\end{table}

\emph{Interior minima of the infidelity curves.} A few curves of Fig.~2(c) of the main text show a sharp downward spike of \(1-\fid_\text{avg}\) inside the plotted range, for \(K_1\)-only pulses within \(0.2\,\rad\) of the second-order-robust seed. The mechanism is a cancellation between \emph{even} Magnus orders: with a pure-\(\sigma_x\) control the even orders lie along \(\sigma_x\) and the odd orders in the \(y\)--\(z\) plane, and the \(\sigma_x\) error angle \(\delta^2 k_2 + \delta^4 k_4 + \dots\) with \(k_2 k_4 < 0\) vanishes at \(\delta^* \approx \sqrt{|k_2/k_4|}\), which reproduces the observed minima; away from the seed the remaining odd part \(\delta^3 k_3\) masks the zero and the spike disappears. The minima are a property of the exact dynamics, not a numerical artefact.

\section{Geometric constraint on closed zero-area error curves near \texorpdfstring{\(\theta \to 0\)}{theta to 0}}
\label{sec:S-geometry}

RIPV on the second-order level set produces convoluted, multi-loop error curves and increased pulse amplitude as the target rotation angle approaches the identity (\(\theta \to 0\); main text and Sec.~\ref{sec:S-r2}). We give a geometric reading of this observation.

For first-order robustness against a given noise channel, the projected error trajectory \(\vec{r}(t) = (m_{1,y}(t), m_{1,z}(t))/\sqrt2\) must close, \(\vec{r}(T) = \vec{r}(0) = 0\). For simultaneous second-order robustness, the net signed area \(\oint \vec r \times \dd{\vec r}\), to which \(m_{2,x}\) is proportional by Eq.~\eqref{eq:sfig-single-control-k2}, must also vanish. The tangent of the curve is \(\dot{\vec r}(t) \propto (\sin\vartheta(t), \cos\vartheta(t))\), so the direction of travel along the curve is the accumulated rotation angle \(\vartheta(t)\), and the angle between the initial and final tangents is exactly the gate angle \(\theta = \vartheta(T)\).

The elementary observation is the following. A closed planar curve whose tangent turns in total by a small angle \(\theta\) (small \emph{turning angle}, measured with sign along the curve) cannot enclose zero signed area unless it crosses itself: a simple closed curve encloses a region of nonzero area with a definite orientation, and by the turning-tangent theorem its tangent turns by \(\pm 2\pi\), not by a small \(\theta\). Hence a curve that is closed, has zero signed area, and has small total turning must contain at least two sub-loops of opposite orientation whose areas cancel, that is, it must self-intersect. This is what the trajectories near \(\theta \to 0\) in \xrautoref{figure}{fig:rob2_qeed} do: they develop two or three loops of alternating orientation whose signed areas sum to zero. As \(\theta \to 0\) the sub-loops must be traversed with \(\vartheta(t)\) going both up and down, which requires \(\Omega(t)\) to change sign with large excursions, and this is the origin of the growth in pulse amplitude and of the smaller singular values of \(J_C\) in that region (Sec.~\ref{sec:S-r2}). This is a necessary condition on one error curve, not a classification of zero-area curves and not a statement about the topology of \(\mathcal Z\).

\section{One family versus isolated points}
\label{sec:S-baselines}

On the level set the gates form \emph{one} continuous family, a curve in \(\mathcal Z\): the integral curve of the gradient flow of \(\theta\) on \(\mathcal Z\) (Sec.~\ref{sec:S-branch-continuity}). Three properties define that: (i) \emph{interpolability}, the pulse interpolated between consecutive samples stays on the level set; (ii) \emph{a well-defined limit object}, the sampled family converges with the step size to one curve that does not depend on the step size or on whether the predictor is used; (iii) hence \emph{robustness along the whole family}, not only at the samples. Properties (i) and (iii) are evaluated here, (ii) in Sec.~\ref{sec:S-branch-continuity}. Being on the level set (\(\|C\|_2\le10^{-10}\) at every sample) is necessary but not sufficient, and neither is (i) on its own: a warm-started per-gate chain is an implicit, approximate continuation and inherits the smoothness that (i) tests, as the results below show. Per-gate solutions are points on a continuously deforming family of fidelity landscapes with no simple description of how they connect; the level set gives the same family a simple description, one level set, one tangent space, one gradient flow, on which interpolability is a checkable statement (chord error \(O(\Delta\theta^{2})\) on \(\mathcal Z\)). Table~\ref{tab:S-persample} collects the measurements.

\begin{table}[t]
  \small
  \caption{The two formulations on the same grid (\(\Delta\theta = 0.05\,\rad\), \(N = 126\) requested gates over \([0,2\pi)\)), \(K_1{+}K_2\) constraints, same corrected seed, same rule for a delivered sample (\(\|C\|_2\le10^{-10}\) and \(1-F\le10^{-10}\) against the requested gate). QCL: per-gate fidelity \(+\lambda\|C\|^2\), warm-started from the previous gate, at the weight \(\lambda_\text{conv} = 1\) fixed a priori and at \(\lambda^{*} = 10^{5}\) found by scanning. QCRL: RIPV on the robustness level set, which has no weight. Sample: \(\|C\|_2\) of the returned pulses. \(1-F\): against the requested gate under exact propagation. Interpolant: \(\|C\|_2\) midway between consecutive samples, cubic Hermite with tangents from central differences of that chain's own samples, the same code for all three; interpolating the level-set chain with the analytic tangents of \(\mathcal Z\) instead gives median \(1.2\times10^{-9}\) and maximum \(2.3\times10^{-4}\). Plateau: the \(10^{-3}\) plateau, the largest \(\delta/\Omega_{\max}\) at which every scanned gate keeps the exact infidelity below \(10^{-3}\) (64 gates per chain; undesigned half-sine \(0.023\)). Numbers such as 5.1e\(-\)13 denote \(5.1\times10^{-13}\).}
  \label{tab:S-persample}
  \setlength{\tabcolsep}{3pt}
  \begin{ruledtabular}
  \begin{tabular}{lccccccc}
  & delivered & \multicolumn{2}{c}{sample \(\|C\|_2\)} & worst & \multicolumn{2}{c}{interpolant \(\|C\|_2\)} & \\
  & (of 126) & median & max & \(1-F\) & median & max & plateau \\
  \hline
  QCL, \(\lambda_\text{conv}\) & 30 & 3.2e\(-\)10 & 4.7e\(-\)5 & 4.6e\(-\)12 & 9.7e\(-\)9 & 8.5e\(-\)4 & 0.105 \\
  QCL, \(\lambda^{*}\) & 123 & 5.1e\(-\)13 & 1.8e\(-\)5 & 5.7e\(-\)4 & 5.9e\(-\)9 & 1.1e\(-\)3 & 0.098 \\
  QCRL & 126 & 3.8e\(-\)16 & 2.8e\(-\)11 & 8.4e\(-\)15 & 4.6e\(-\)9 & 3.3e\(-\)4 & 0.111 \\
  \end{tabular}
  \end{ruledtabular}
\end{table}

\subsection{Two formulations of robust-family synthesis}
\label{sec:S-two-formulations}

Both arms were run on the same descending grid over \([0,2\pi)\) at \(\Delta\theta = 0.05\,\rad\), from the same corrected seed, in one chart (\(p = 7\)), with one \(K_1{+}K_2\) evaluator and one rule for a delivered sample, \(\|C\|_2 \le 10^{-10}\) and nominal infidelity \(\le10^{-10}\) against the requested gate. \emph{QCL, per-gate optimisation on the gate's own landscape}: each requested gate \(R_x(\theta_k)\) is obtained by a quasi-Newton optimiser with analytic gradient on \(1-F + \lambda\|C\|^{2}\), warm-started from the previous gate's optimiser output, which is what a practitioner does; it is run at two weights, \(\lambda_\text{conv} = 1\) fixed a priori and \(\lambda^{*} = 10^{5}\) found by scanning. \emph{QCRL, RIPV on one target-independent robustness level set}: the tangent predictor along \(\mathcal Z\) followed by the corrector, which returns the pulse to \(C = 0\) at the requested angle. A cold start at every gate is not compared: a chain that is not continuous by construction should not be interpolated at all.

Table~\ref{tab:S-persample} reports where the returned samples lie, how accurate the returned gates are, where the interpolant between consecutive samples lies, and how robust the chain is. The two weights fail in opposite directions. At \(\lambda_\text{conv}\) the gates are right and the constraint is not: no gate is above the infidelity rule, but only 30 of the 126 samples reach the level set. At \(\lambda^{*}\) the constraint is mostly met and the gates are not: 123 samples reach the level set, but three gates are above the infidelity rule, the worst at \(5.7\times10^{-4}\). RIPV delivers both at once. Under the same interpolation recipe all three chains behave alike, the \(O(\Delta\theta^{2})\) chord error dominating, so the interpolant is not what distinguishes them; only the analytic tangents of \(\mathcal Z\), which RIPV records at every sample and a per-gate chain does not have, improve on it (Fig.~\ref{fig:S-qcls}b). The \(10^{-3}\) plateau follows the same trade, and in the same direction: \(0.111\) for RIPV, against \(0.105\) at \(\lambda_\text{conv}\) and \(0.098\) at \(\lambda^{*}\), the scanned weight scoring worst of the three because its worst gate already sits at \(5.7\times10^{-4}\) with the noise switched off, within a factor of two of the \(10^{-3}\) threshold the plateau is measured against. An undesigned half-sine of the same length gives \(0.023\).

The change of paradigm is what the table measures. On the gate's own landscape the robust controls of different gates are the solutions of different problems, and nothing describes how they connect; on one target-independent level set they are points of a single curve, interpolable, step-size convergent and robust along its whole length by construction. The comparison holds for \(\Delta\theta\le0.05\,\rad\), well below the \(0.2\,\rad\) step at which a sweep stops tracking the family (Sec.~\ref{sec:S-branch-continuity}). In this single-axis model the exact propagator collapses to \(R_x(\theta(\vecA))\), so the fidelity term of the per-gate objective is unusually cheap and unusually smooth; the drift off the level set does not depend on this.

\subsubsection{The penalty weight}
\label{sec:S-tradeoff}

The two formulations differ in what robustness is in them. In the per-gate objective it is one term, weighed against the fidelity through \(\lambda\); the returned pulse is a compromise between the two, and where it sits between them depends on the weight. In the level-set formulation robustness is an equation, \(C(\vecA) = 0\), and the corrector solves it, with the gate angle as a second equation rather than a competing term, so nothing is traded.

\begin{figure*}[t]
  \centering
  \figvOnly{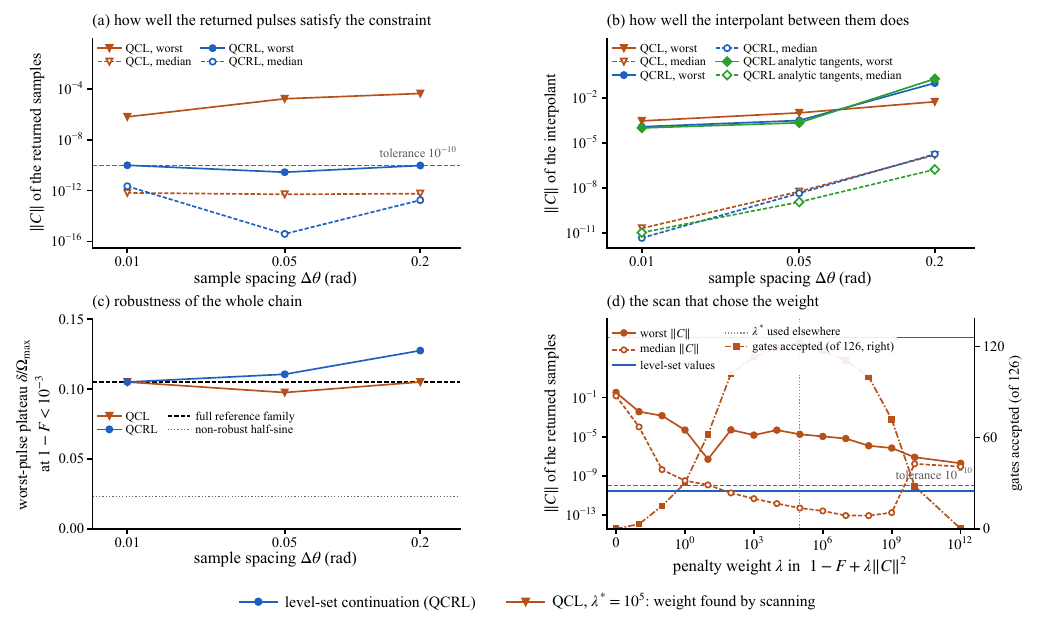}{width=0.9\textwidth}
  \caption{The two constructions of Fig.~4 across the whole sampling grid: RIPV, and the same per-gate fidelity penalised by the robustness residual. (a) Worst and median \(\|C\|_2\) of the returned samples against the sampling spacing; the level-set chain stays under the tolerance at every spacing, the penalty chain has a well-behaved median but a worst gate five to eight orders above it. (b) Worst and median \(\|C\|_2\) of the interpolant midway between consecutive samples, a cubic Hermite whose tangents are central differences of each chain's own samples, so both constructions are interpolated by identical machinery; the extra series uses the analytic tangents of the level set, which only the level-set chain has. The midpoint error is the chord error of the sampling and falls steeply with spacing for both; at the \(0.2\,\rad\) stress point the level-set chain has left the family (Sec.~\ref{sec:S-branch-continuity}), which is why its interpolant is the worst of the three there. (c) \(10^{-3}\) plateau of each chain, against the non-robust half-sine and the full reference family. (d) The weight scan that fixed \(\lambda^{*} = 10^{5}\), at the spacing of Fig.~4: the worst sample \(\|C\|_2\) never reaches the tolerance at any weight, and no weight delivers all 126 gates (best 123).}
  \label{fig:S-qcls}
\end{figure*}

No rule fixes \(\lambda\), and the scan shows what turns on it. At \(\lambda = 1\), the value one would set in advance, the returned gates are accurate, the worst \(1-F\) against the requested angle being \(5\times10^{-12}\), but only 30 of the 126 samples reach the level set. At \(\lambda^{*} = 10^{5}\), the value found by scanning the tested decades on the same grid, 123 samples reach it, but the worst gate has drifted from the one requested by \(5.7\times10^{-4}\) in infidelity, so at the \(10^{-3}\) level it is no longer that gate. No weight in the scanned range delivers both, and identifying \(\lambda^{*}\) as the better weight requires the level-set criterion itself as the yardstick: it is the acceptance rule, not the objective, that ranks the weights. We use \(\lambda^{*}\) for the QCL arm of Table~\ref{tab:S-persample} and of Fig.~4, so that the comparison is against the best setting we found rather than a convenient one; the scan is Fig.~\ref{fig:S-qcls}(d). That setting is not one a practitioner can fix in advance: \(\lambda^{*}\) is the best of the fifteen weights scanned, \(\lambda = 0\) and \(10^{-2}\) to \(10^{12}\), each a complete 126-gate sweep, ranked after the fact by the very acceptance rule the constraint formulation enforces by construction. Even at \(\lambda^{*}\) three gates stay off the level set, and those same three are the ones above the infidelity rule; at \(\lambda_\text{conv}\), the weight fixed a priori, 96 of the 126 stay off it. What the \(\lambda^{*}\) row of Table~\ref{tab:S-persample} and the \(\lambda^{*}\) arm of Fig.~4 report is therefore an upper bound on what per-gate penalty optimisation delivers in practice, not what it typically delivers. The constraint formulation raises none of this, having no weight: the residual and the requested angle are both equations that the corrector solves. We penalise \(\|C\|^{2}\), the standard smooth choice.

\emph{Two warm starts, two landscapes.} Both arms reuse the previous solution, and the reuse is not the same operation. In the per-gate arm the previous parameters are handed to a \emph{new} objective: the target has moved, so \(1-F\) is a different function of \(\vecA\) with a different minimiser, and the optimiser descends that new landscape from wherever the old solution lies. Nothing in that descent refers to \(C = 0\), and the chain does not return to the level set it may have started on. In RIPV the landscape does not move: \(C\) is target-independent, its level set is one fixed object, and the previous solution is a point of it, so the step is not a re-optimisation but a move along the set followed by a projection back onto it at the requested angle.

For completeness: a per-gate augmented-Lagrangian method, which updates a multiplier estimate instead of raising \(\lambda\), would also drive \(C\) to zero at each gate (we did not run it). It would remain per-gate: no family, no tangents, no limit curve, so the statement of this section is unaffected.

\subsection{Step-size convergence of the family and interpolation}
\label{sec:S-branch-continuity}

\emph{The family as an integral curve.} The predictor direction \(v = N N^{T} q/\eta^{2}\) of Eq.~\eqref{eq:sfig-nullity-aware-predictor} is a vector field on \(\mathcal Z\), and the family is the solution of \(\dd\vecA/\dd\theta = v(\vecA)\) through the seed. The RIPV predictor \(\vecA + \Delta\theta\,v(\vecA)\) is the explicit Euler step of this ODE, and the corrector, Eq.~\eqref{eq:sfig-locked-newton}, is the projection of the Euler point onto \(\mathcal Z \cap \{\theta = \theta_\text{req}\}\), so the sweep is a first-order integrator with global error \(O(\Delta\theta)\). RIPV without the predictor is the same integrator: the corrector then starts from the previous pulse, and its first iteration solves \([J_C;\,\nabla\theta^{T}]\,\Delta\vecA = [0;\,\Delta\theta]\) in the least-norm sense, i.e.\ \(\Delta\vecA = \Delta\theta\,v(\vecA)\), which is the predictor displacement; the two land on the same points, the second at one extra iteration. To test this, the ODE was integrated with an adaptive high-order integrator projected onto \(\mathcal Z\cap\{\theta\}\) after every step (rank 3 throughout, no fold), and the sweeps were repeated at \(\Delta\theta = 0.00125\)--\(0.2\,\rad\). The maximum distance of the sweep to this reference curve halves with each halving of the step below \(0.01\,\rad\) (\(3.6\times10^{-2}\) at \(0.01\,\rad\), \(5.9\times10^{-3}\) at \(0.00125\,\rad\)): first-order convergence to the curve itself. The error is accrued while crossing a short fast stretch near \(\theta \approx 1.97\,\rad\), where \(\|\dd\vecA/\dd\theta\|\) peaks at two orders of magnitude above its value elsewhere, and is then frozen because the flow below is slow: offsets between sweeps of different spacing are discretisation error, not a jump to another family. At \(\Delta\theta = 0.2\,\rad\), many widths of the fast stretch, the sweep leaves the neighbourhood of the curve: every point is still a fully accepted robust pulse, but the sweep is not certified to track the family. The family of the main text is therefore a well-defined curve, and a step below the width of the fast stretch (\(\Delta\theta \lesssim 10^{-2}\,\rad\)) places a sweep in the asymptotic regime.

\emph{Interpolation between RIPV samples.} For every pair of adjacent RIPV points the midpoint pulse was formed by cubic Hermite interpolation with the recorded tangents \(v_k\), and \(\|C\|_2\) was evaluated before any correction: the median residual is \(10^{-11}\) at \(\Delta\theta = 0.01\,\rad\) and \(10^{-9}\) at \(0.05\,\rad\), and every midpoint is corrected onto the level set at its requested angle by a single corrector call, with no failures at any spacing. The recorded tangents, available because the tangent space of \(\mathcal Z\) is explicit, are what make the Hermite midpoints reliable.

\subsection{Comparison on the metrics of Refs.~\cite{preti2022continuous,sauvage2022optimal}}
\label{sec:S-ref2728}

The neural-network family-map methods of Refs.~\cite{preti2022continuous,sauvage2022optimal}, which are Refs.~[27] and~[28] of the main text, characterise a learned family by the infidelity at family parameters not seen during training, after learning from \(N_a\) fidelity-optimised anchors. Ref.~\cite{sauvage2022optimal} reports a mean infidelity of \(2\)--\(3\times10^{-4}\) over 250 unseen targets of a three-parameter single-qubit family (no noise; 400 training iterations of 128 sampled targets); Ref.~\cite{preti2022continuous} reports averages below \(10^{-4}\) over 1000 test points of its single-qubit families after \(N\) independent GRAPE optimisations (\(N\) up to \(10^{4}\)), and is adaptive (the hardware offset is a network input) rather than robust. On the same metric restricted to the gate angle, the RIPV \(R_x(\theta)\) family (\(K_1{+}K_2\) constraints) interpolated by cubic Hermite polynomials between \(N_a = 8\), \(16\), \(32\) and \(64\) anchors gives mean infidelities of \(9.0\times10^{-7}\) and \(2.2\times10^{-9}\) for \(N_a = 8\) and \(16\), falling below \(10^{-11}\) for \(N_a \ge 32\), over 200 uniformly drawn held-out angles, and a single corrector call returns every held-out gate to the exact family. The robustness of the interpolated pulses at unseen angles is that of the dense family for \(N_a \ge 16\) (\(10^{-3}\) plateau \(0.11\) in \(\delta/\Omega_{\max}\)). Against these learned family maps the level-set route needs 16 anchors against \(10^{2}\)--\(10^{4}\) fidelity-optimised ones, as a consequence of the formulation, maintaining robustness on one level set instead of optimizing fidelity at many anchors, and not of the RIPV algorithm itself. These numbers are comparable in kind but not in absolute value: the Hamiltonians, the dimension of the family, the noise treatment and the control bounds differ, and the multi-qubit, leakage and gate-time results of those papers have no counterpart here. The methods themselves were not reproduced; the comparison is on their reported metric only.

\subsection{Sweep direction and equivalent gates}
\label{sec:S-direction}

All reported families are one-way sweeps from the corrected \(R_x(2\pi)\) seed down to \(\theta = 0\). Sweeping in the other direction from the \(\theta = \pi\) point of the reported family retraces it in both directions; sweeping upward from the family's own \(\theta = 0\) endpoint does not, because the downward direction is the contracting direction of the gradient flow on the fast stretch near \(\theta \approx 1.97\,\rad\) and the upward direction the expanding one: this is why the reported family is step-size convergent (Sec.~\ref{sec:S-branch-continuity}), and the upward sweep from \(\theta = 0\) lands on another, fully accepted but less robust family on the level set (\(10^{-3}\) plateau \(0.054\) against \(0.105\)). Continuing the seed upward from \(2\pi\) to \(4\pi\), or from \(0\) to \(-2\pi\), gives for every gate \(R_x(\theta \pm 2\pi) = -R_x(\theta)\) a different pulse from the reported one: the parametric curve does not close modulo \(2\pi\), as expected of a family parameterized by the pulse area, which is not reduced modulo \(2\pi\), and these equivalent-gate families are comparably robust gate by gate but their worst pulse is worse (\(10^{-3}\) plateaus \(0.075\) and \(0.083\) against \(0.105\)).

\section{Two-qubit portability check}
\label{sec:S-twoqubit}

This section is a \emph{portability} check of the single-qubit pulses on a hardware-native entangling family, not a new two-qubit result: leakage into non-computational states, coupler asymmetry and noise outside the subspace are not modelled. Applying the pulse used for \(R_x(\theta)\) to the two-qubit operator \(\sigma_x\sigma_x + \sigma_y\sigma_y\), with coupling \(g(t) = \Omega(t)/2\), gives the parametric gate
\begin{align}
    \label{eq:RXY-def}
    R_{XY} (\theta) = \exp\left( -i\, \theta\, \frac{\sigma_x \sigma_x + \sigma_y \sigma_y}{4} \right) \:.
\end{align}
With this definition, and the standard convention that iSWAP has \(+i\) off-diagonal entries in the \(\{\ket{01},\ket{10}\}\) block, a direct matrix check gives
\begin{equation}
  R_{XY}(\tfrac{\pi}{2}) = \sqrt{\iswap}^{\,\dagger}, \qquad
  R_{XY}(\pi) = \iswap^{\dagger}, \qquad
  R_{XY}(2\pi) = \sigma_z\otimes\sigma_z, \qquad
  R_{XY}(4\pi) = I ,
\end{equation}
so the \(\theta \in [0, 2\pi]\) family contains \(\sqrt{\iswap}^{\dagger}\) and \(\iswap^{\dagger}\) (and their inverses by reversing the sign of \(\Omega\)); the period in \(\theta\) is \(4\pi\). Within the computational subspace the control and noise Hamiltonians are
\begin{align}
  \label{eq:Hc-for-RXY}
  \Hc(t) & = \frac{\Omega(t)}{2} \cdot \frac{\sigma_x \sigma_x + \sigma_y \sigma_y}{2} \\
  \Hn & = \frac{\delta}{2} \cdot \frac{\sigma_z I - I \sigma_z}{2} \:,
\end{align}
\(\Hn\) being a noise on the detuning of the two qubits due to an unknown frequency shift.

\emph{Subspace isomorphism.} On the ordered basis \(\{\ket{01}, \ket{10}\}\), \((\sigma_x\sigma_x + \sigma_y\sigma_y)/2\) acts as \(\sigma_x\) and \((\sigma_z I - I\sigma_z)/2\) acts as \(\sigma_z\), while both annihilate \(\ket{00}\) and \(\ket{11}\). Restricted to the single-excitation subspace, \(\Hc\) and \(\Hn\) are therefore exactly \(\Omega(t)\sigma_x/2\) and \(\delta\sigma_z/2\), the single-qubit model of Sec.~\ref{sec:S-r1}, and \(\Usc(T) = R_{XY}(\theta)\) with the same \(\theta = \int\Omega\). The toggling-frame generators \(K_1, K_2\) are those of the single-qubit problem embedded in the subspace, so every pulse with \(C(\vecA) = 0\) for \(R_x(\theta)\) has \(C = 0\) for \(R_{XY}(\theta)\) as well; the robustness transfers exactly, and the only new ingredient in the fidelity is the two spectator states. Since \(\ket{00}\) and \(\ket{11}\) are unaffected, the error matrix is \(M = I_2 \oplus M_{(2)}\), and Eq.~\eqref{eq:sfig-fidelity} with \(d = 4\) gives, writing \(\operatorname{Tr}M_{(2)} = 2 - \epsilon\), a two-qubit infidelity \(\tfrac{2}{5}\operatorname{Re}\epsilon\) against the single-qubit \(\tfrac{2}{3}\operatorname{Re}\epsilon\) to leading order, a ratio of \(3/5\). The computed ratio over all (pulse, detuning) points of the second-order family of Sec.~\ref{sec:S-r2} has median \(0.600\) and minimum \(0.593\); it rises to \(0.68\) only as \(\delta/\Omega_{\max} \to 0.3\), where \(\epsilon\) is no longer small. The check verifies that the single-qubit families port without change to an \(XY\)-type coupler model; it is not a two-qubit optimisation result.

\section{Provenance and reproducibility}
\label{sec:S-provenance}

Every numerical result quoted in this supplement is tied to an evidence directory in an evidence archive containing the run configuration, a manifest with input hashes, the metrics table, the software environment, the standard output, and a status record; Table~\ref{tab:S-provenance} maps each section and figure to its directory, and every listed directory carries these records exactly as produced by the run, without tuning or selective re-runs. Code, seeds, evidence manifests and the data behind this Supplement are archived in a private repository available to the referees on request; the manifest identifiers in Table~\ref{tab:S-provenance} name the archived directories.

\emph{Scope.} The demonstrated positive scope is the \(p = 7\) single-qubit \(R_x(\theta)\) model with coherent quasistatic \(\sigma_z\) noise, its dual-control extension of Sec.~\ref{sec:S-xyz}, and the algebraic two-qubit embedding of Sec.~\ref{sec:S-twoqubit}. The robustness constraint is target-independent at the definition level; it still depends on the system Hamiltonian, noise operator, gate time, frame, pulse chart, and normalisation.

\begin{table*}[!t]
  \scriptsize
  \caption{Evidence directories behind each section and figure; each holds the six-file record described in the text.}
  \label{tab:S-provenance}
  \begin{ruledtabular}
  \begin{tabular}{p{4.6cm}p{5.4cm}p{6.6cm}}
  section / figure & evidence directory & contents \\
  \hline
  Secs.~\ref{sec:S-algorithm}, \ref{sec:S-noise-scan} & \texttt{EVID-W3-SEED-EXACT-001} & seed validation by exact propagation; order-1 and order-2 truncation errors \\
  Sec.~\ref{sec:S-r1}; Fig.~2 main & \texttt{EVID-CL-K1-LOCKED-CORRECTOR-001} & \(K_1\)-only sweep, \Nkone{} pulses, fixed step \(0.01\,\rad\) \\
  Fig.~1(b) main; Sec.~\ref{sec:S-pca} & \texttt{EVID-CL-K1-LOCKED-CORRECTOR-001} (\texttt{derived\_figures/cl\_fig01}) & PCA and residual-susceptibility surface of the \Nkone{}-point family \\
  Table~\ref{tab:S-pulse-metrics} & \texttt{EVID-CL-PULSE-METRICS-001} & peak, RMS, area and \(f_{99}\) bandwidth of seed, reference and every family \\
  Sec.~\ref{sec:S-r2} & \texttt{EVID-CL-K1K2-MULTISEED-COVERAGE-001} & \(K_1{+}K_2\) sweeps from five seeds at step \(0.0025\,\rad\), monotone from every seed \\
  Sec.~\ref{sec:S-r2}; Fig.~2 main & \texttt{EVID-CL-K1K2-LOCKED-CORRECTOR-001} & the \Nktwo{}-point family (step \(0.0025\,\rad\)) \\
  Sec.~\ref{sec:S-noise-scan}; Fig.~\ref{fig:S-noise-scan} & \texttt{EVID-CL-MAGNUS-DELTAT-SCAN-002} & exact versus truncated propagators, 12 pulses per family \\
  Sec.~\ref{sec:S-noise-scan}; Table~\ref{tab:S-checkpoints}; Fig.~2(c,f) main & \texttt{EVID-CL-FAMILY-NOISE-LOCKED-001} & exact infidelity curves of every pulse of the families, mixed grid \\
  Sec.~\ref{sec:S-noise-scan} (interior minima) & \texttt{EVID-CL-INTERIOR-MINIMA-001} & \(k_2\), \(k_3\), \(k_4\) and exact dip location for the near-seed \(K_1\)-only pulses \\
  Sec.~\ref{sec:S-xyz} & \texttt{EVID-CL-XYZ-DUAL-CONTROL-001} & landed dual-control seed; \(10^{-3}\) plateaus at the seed alone (Table~\ref{tab:S-xyz-checkpoints}) \\
  Sec.~\ref{sec:S-xyz}; Fig.~3 main & \texttt{EVID-CL-XYZ-LOCKED-CORRECTOR-001} & dual-control family, \XYZN{} points \\
  Sec.~\ref{sec:S-xyz}; Table~\ref{tab:S-xyz-checkpoints}; Fig.~3(d--g) main & \texttt{EVID-CL-XYZ-NOISE-LOCKED-001} & exact infidelity curves of the dual-control family \\
  Sec.~\ref{sec:S-twoqubit} & \texttt{EVID-W3-RXY-CONVENTION-001} & matrix check of the \(R_{XY}\) convention \\
  Sec.~\ref{sec:S-twoqubit} & \texttt{EVID-CL-TWOQUBIT-PORTABILITY-001} & \(4\times4\) infidelity of \(R_{XY}(\theta)\) for the \Nktwo{}-point family; \(3/5\) ratio \\
  Sec.~\ref{sec:S-two-formulations}; Table~\ref{tab:S-persample}; Fig.~\ref{fig:S-qcls}; Fig.~4 main & \texttt{EVID-CL-WARM-QCLS-002} & per-gate runs at several weights and starts, and the level-set chains; interpolability, identity of the curve, plateaus \\
  Sec.~\ref{sec:S-tradeoff}; Table~\ref{tab:S-persample}; Fig.~4 main; Fig.~\ref{fig:S-qcls} & \texttt{EVID-CL-LAMBDA-SCAN-001} & weight scan in the same harness, from which \(\lambda^{*}\) is taken; the two arms of Table~\ref{tab:S-persample} and their interpolants \\
  Sec.~\ref{sec:S-branch-continuity} & \texttt{EVID-CL-PATH-CONVERGENCE-001} & reference curve of the gradient flow of \(\theta\) on \(\mathcal Z\); first-order step-size convergence of RIPV with and without the predictor \\
  Sec.~\ref{sec:S-branch-continuity} & \texttt{EVID-CL-BRANCH-CONTINUITY-002} & Hermite, spline and linear midpoint interpolation between RIPV samples at three spacings \\
  Sec.~\ref{sec:S-ref2728} & \texttt{EVID-CL-REF2728-TERMS-001} & held-out infidelity of Hermite interpolants between \(N_a = 8\)--\(64\) anchors, corrector call, robustness at unseen angles \\
  Sec.~\ref{sec:S-direction} & \texttt{EVID-CL-DIRECTION-SWEEPS-001} & reverse and bidirectional \(K_1{+}K_2\) sweeps; second family, plateaus \\
  \end{tabular}
  \end{ruledtabular}
\end{table*}

\bibliography{ref} 
\bibliographystyle{apsrev4-1}